\documentclass[twocolumn, prl, a4paper, 10pt, superscriptaddress, nopacs, floatfix,longbibliography]{revtex4-1}
\usepackage{siunitx}
\usepackage{graphicx}
\usepackage{xcolor}
\usepackage{physics}
\usepackage{nicefrac}
\usepackage{bm}
\usepackage{float}
\usepackage[utf8]{inputenc}
\usepackage[colorlinks, citecolor=blue, linkcolor=black]{hyperref}
\usepackage{ulem}
\usepackage{booktabs}
\usepackage{multirow}
\usepackage{xspace}

\newcommand{\VB}{V$_\text{B}^-$\xspace}

\begin{document}

\title{Spin coherence of boron-vacancy centers in atomically-thin hexagonal boron nitride}

\author{T. Clua-Provost}
\author{J. Lacaze}
\affiliation{Laboratoire Charles Coulomb, Université de Montpellier and CNRS, 34095 Montpellier, France}
\author{J. Frauni\'e}
\affiliation{Université de Toulouse, INSA-CNRS-UPS, LPCNO, 135 Avenue Rangueil, 31077 Toulouse, France}
\author{Z. Mu}
\affiliation{Laboratoire Charles Coulomb, Université de Montpellier and CNRS, 34095 Montpellier, France}
\author{D. Pozs\'ar}
\author{A. T\'ark\'any}
\author{V.~Iv\'ady}
\affiliation{Department of Physics of Complex Systems, Eötvös Loránd University, Budapest, Hungary}
\affiliation{MTA–ELTE Lendület “Momentum” NewQubit Research Group, Pázmány Péter sétány 1/A, Budapest, Hungary}
\author{T.~Poirier}
\author{J.~H.~Edgar}
\affiliation{Tim Taylor Department of Chemical Engineering, Kansas State University, Kansas 66506, USA}
\author{B.~Gil}
\affiliation{Laboratoire Charles Coulomb, Université de Montpellier and CNRS, 34095 Montpellier, France}
\author{G. Cassabois}
\affiliation{Laboratoire Charles Coulomb, Université de Montpellier and CNRS, 34095 Montpellier, France}
\affiliation{Institut Universitaire de France, 75231 Paris, France}
\author{C.~Robert}
\affiliation{Université de Toulouse, INSA-CNRS-UPS, LPCNO, 135 Avenue Rangueil, 31077 Toulouse, France}
\author{V. Jacques}
\email{vincent.jacques@umontpellier.fr}
\affiliation{Laboratoire Charles Coulomb, Université de Montpellier and CNRS, 34095 Montpellier, France}

\begin{abstract}
We investigate the spin coherence of negatively charged boron vacancies (\VB) embedded in few-layer hexagonal boron nitride (hBN), a promising two-dimensional (2D) platform for quantum sensing technologies. We show that reducing the hBN thickness to the few-layer regime does not compromise spin coherence, indicating that surface proximity has a negligible impact on the decoherence of \VB centers, in contrast to many other solid-state spin systems. Remarkably, in samples with high defect densities, reducing the flake thickness can even enhance spin coherence by suppressing electron-spin-induced decoherence channels. Using dynamical decoupling sequences, we finally show that \VB centers in few-layer hBN combine microsecond-scale spin coherence times with atomic-scale proximity to the surface. These results mark an important step toward the development of 2D quantum sensing platforms based on spin defects in van der Waals materials.

\end{abstract} 

\maketitle

Embedding optically active spin defects into van der Waals materials offers a promising route toward flexible two-dimensional (2D) quantum sensors that could be readily integrated into complex material architectures with sensing spins placed in atomic-scale proximity to a target sample. Among the most advanced platforms of this kind is the negatively charged boron vacancy (\VB) center in hexagonal boron nitride (hBN)~\cite{ReviewTongCanLi,Vogl2026}. This point defect features a spin-triplet ground state that can be optically initialized and read out, enabling optically detected magnetic resonance (ODMR) spectroscopy~\cite{Gottscholl2020}, a key tool for quantum sensing. Over the past few years, numerous proof-of-concept sensing experiments have been reported using this platform, including magnetic-field imaging in van der Waals heterostructures~\cite{Du2021,PhysRevApplied.18.L061002,Tetienne2023,Mu2025,Harvard2025}, strain sensing~\cite{GaoStrain2022,ZhaoStrain2026}, spin-wave imaging~\cite{Rita2024,Zang2025,Toeno26}, and the detection of paramagnetic ions in liquids by relaxometry~\cite{robertson_detection_2023, gao_quantum_2023}. To date, however, most of these studies have relied on hBN flakes tens of nanometers thick, {\it i.e.} far from the 2D limit. Reducing the hBN thickness therefore remains a key step toward bringing the sensing spins closer to the target sample and thereby increasing the amplitude of the detected signal. This is particularly important for applications in nanoscale nuclear magnetic resonance spectroscopy, where magnetic signals scale with distance as $1/d^3$~\cite{RevModPhys.89.035002,daly2025}.\\
\indent Recent studies have demonstrated that \VB centers retain their stability and spin-dependent optical properties in few-layer hBN flakes~\cite{DurandPRL2023,Zhou2024, CluaNanoLett2024,Jules2026}, despite their nanoscale proximity to the surface, which often promotes charge-state conversion of solid-state spin defects~\cite{PhysRevB.82.115449,PhysRevB.83.081304,PhysRevLett.122.076101}. Whether this robustness extends to spin coherence properties, however, still remains an open question. Although the spin coherence of \VB centers has been extensively characterized in bulk and thick hBN flakes~\cite{haykal2021decoherence,Gong2023NatCom,Rizzato2023,Tarkanyi2026,Lee2026}, it remains unexplored in the few-layer limit where surface-induced decoherence processes could become significant. This knowledge gap limits our understanding of the potential of ultrathin hBN for nanoscale quantum sensing.\\
\begin{figure}[b]
  \centering
  \includegraphics[width = 8cm]{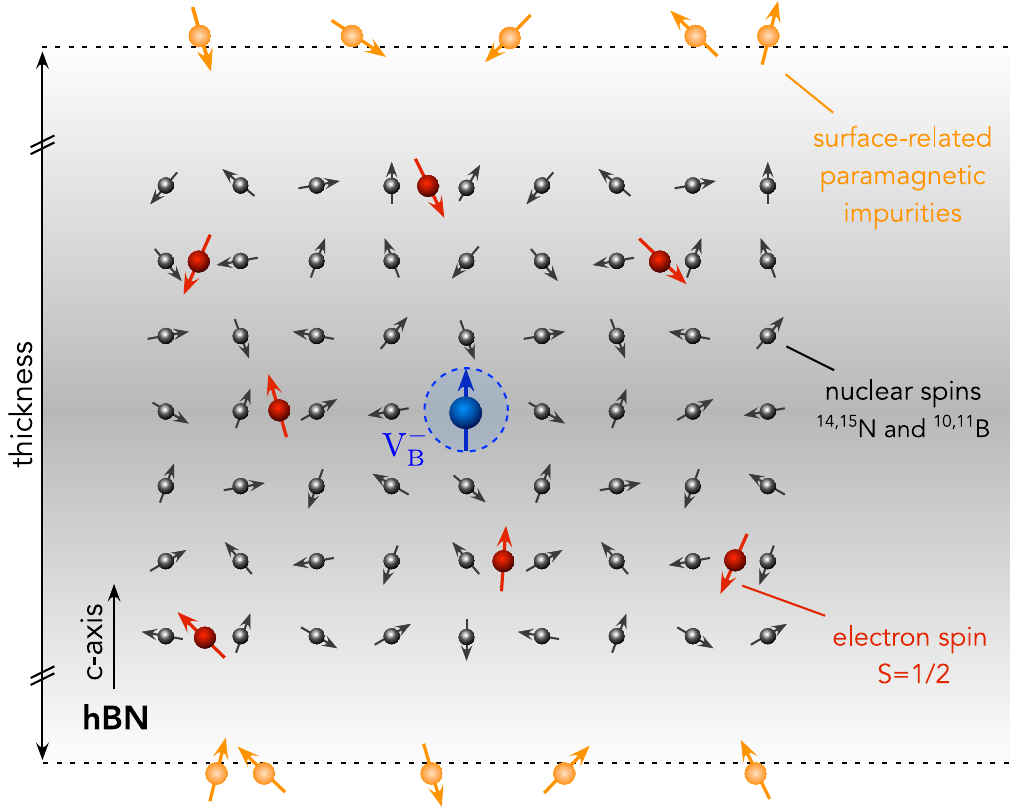}
  \caption{Schematic illustration of the three main sources of magnetic noise that can contribute to spin dephasing of the \VB center in hBN: lattice nuclear spins (gray arrows), electron-spin impurities (red arrows), and surface-related paramagnetic centers (orange arrows). }
    \label{fig1}
\end{figure}
\indent In this work, we investigate the spin coherence time ($T_2$) of \VB centers embedded in few-layer hBN flakes. By comparing spin-echo measurements in thick and ultrathin flakes, we first show that spin coherence is not degraded in the few-layer limit, showing that surface proximity has a negligible impact on decoherence. Remarkably, reducing the flake thickness can even enhance spin coherence in samples with high defect densities, by suppressing electron-spin-induced decoherence processes. Using dynamical decoupling sequences, we finally show that \VB centers in few-layer hBN combine microsecond-scale spin coherence times with atomic-scale proximity to the surface.\\
\indent Like all solid-state spin defects, the spin coherence of \VB centers in hBN is primarily limited by their interaction with a bath of fluctuating magnetic moments. Several sources of magnetic noise can contribute to spin dephasing in hBN, as sketched in Fig.~1. First, fluctuations of a dense bath of nuclear spins in the hBN lattice impose an intrinsic upper bound on the spin coherence time of \VB centers. Although isotopic enrichment with $^{10}$B and $^{15}$N slightly reduces nuclear-spin-induced dephasing, the resulting decoherence rate remains as high as $\Gamma_{2,n} \sim (220~\mathrm{ns})^{-1}$ at low magnetic fields~\cite{Gong2024,Clua2023,Tarkanyi2026,Lee2026} [see SI and Fig.~3(d)]. Second, fluctuations of electron spins associated with point defects, whether intrinsic to hBN or introduced during the engineering of \VB centers, constitute an additional source of decoherence~\cite{haykal2021decoherence}, with a characteristic rate $\Gamma_{2,e}$. Third, interaction with a bath of paramagnetic centers located at the hBN surface may introduce a further source of dephasing with a rate $\Gamma_{2,s}$. Such surface-related dephasing, which commonly limit the spin coherence of near-surface spin defects in bulk crystals such as shallow nitrogen-vacancy (NV) centers in diamond~\cite{myers_probing_2014,rosskopf_investigation_2014,romach_spectroscopy_2015}, might become critical for \VB centers hosted in atomically thin hBN flakes. Assuming independent decoherence channels, the spin coherence time of \VB centers can then be approximated by
\begin{equation}
\frac{1}{T_2} \approx \Gamma_{2,n} + \Gamma_{2,e} + \Gamma_{2,s} \ .
\label{eq1}
\end{equation}
Here, $\Gamma_{2,n}$ is fixed by the isotopic configuration of the hBN latice, whereas $\Gamma_{2,e}$ and $\Gamma_{2,s}$ are expected to scale with defect density and surface proximity, respectively.

\indent In this work, we employ monoisotopic h$^{10}$B$^{15}$N crystals in which \VB centers are created by neutron irradiation [Fig.~2(a)]~\cite{Li2021,EdgarAdvMat,Lacaze2026}. To explore two distinct regimes of defect densities, a first crystal (S$_1$) was exposed to a neutron irradiation dose of $1.4\times10^{16}$~neutrons/cm$^2$, while a second crystal (S$_2$) received a tenfold higher dose of $1.4\times10^{17}$~neutrons/cm$^2$. These neutron-irradiated crystals were mechanically exfoliated to obtain hBN flakes, which were transferred onto a SiO$_2$(85~nm)/Si substrate and characterized by atomic force microscopy (AFM) to determine their thickness. However, accurately quantifying the number of hBN layers by AFM is challenging owing to the unavoidable presence of a thin contamination layer between the SiO$_2$ substrate and the exfoliated hBN flake~\cite{Gorbachev2011}. Indeed, monolayer hBN deposited on SiO$_2$ can exhibit  an apparent AFM height of $\sim1$--$2$~nm, although the interlayer distance in bulk hBN is $0.33$~nm~\cite{Gorbachev2011,Rousseau2021}. Given this uncertainty, the thinnest flakes studied in this work, with a measured AFM height of around $3$~nm [Fig.~2(b)], are estimated to comprise approximately 4--7 layers and are hereafter referred to as few-layer hBN. The spin properties of \VB centers embedded in these ultrathin hBN flakes were studied using ODMR spectroscopy with a scanning confocal microscope operating under ambient conditions.

 \begin{figure}[t]
  \centering
  \includegraphics[width = 8.6cm]{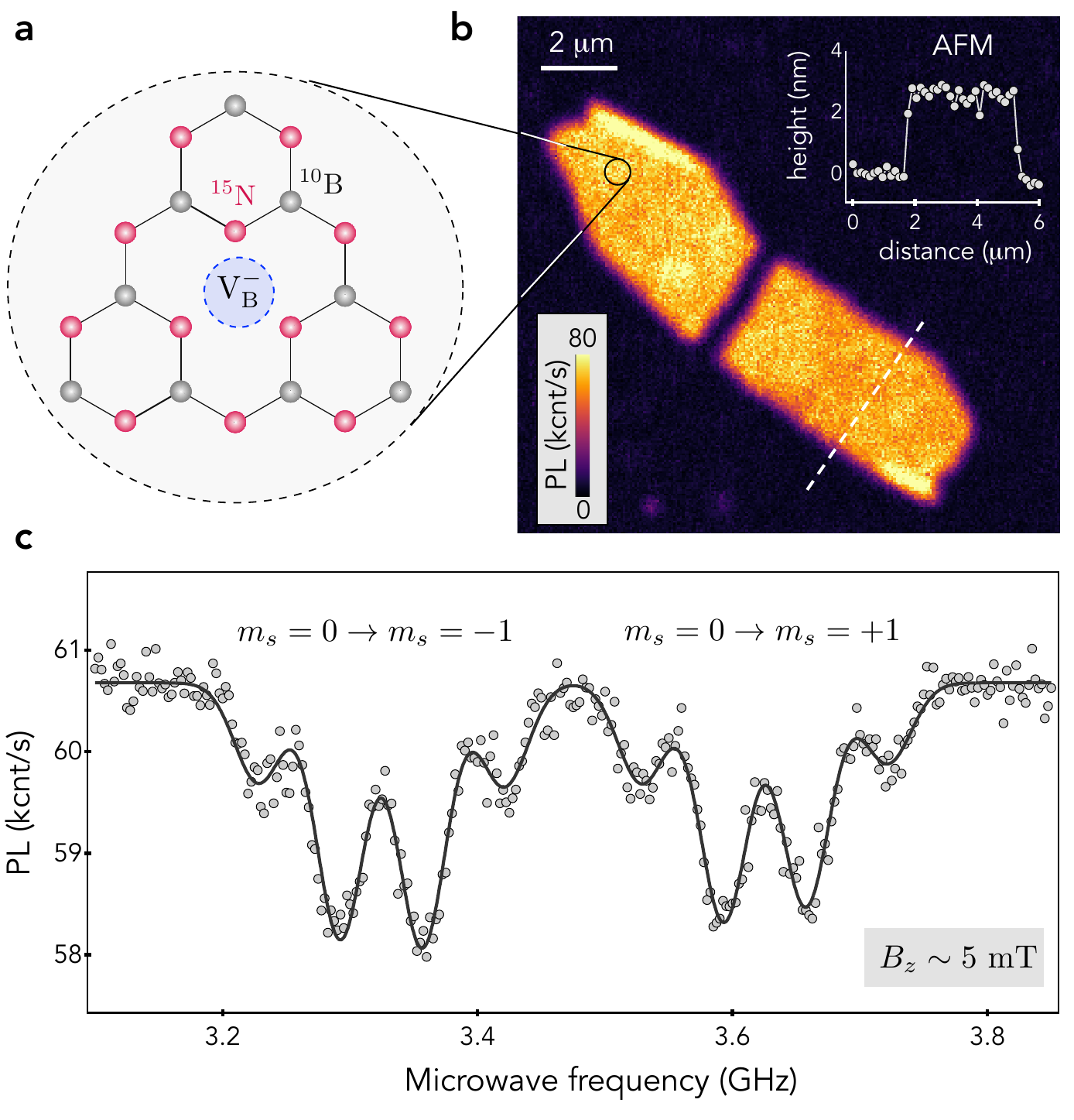}
  \caption{(a) Atomic structure of the \VB center in a h$^{10}$B$^{15}$N crystal. (b) PL raster scan of a few-layer flake exfoliated from sample S$_1$. Inset: AFM topography line profile recorded across the flake. (c) ODMR spectrum recorded under a static magnetic field $B_z \approx 5$ mT aligned with the hBN $c$-axis. }
 \label{fig2}
\end{figure}
\begin{figure*}[t!]
  \centering
  \includegraphics[width = 18cm]{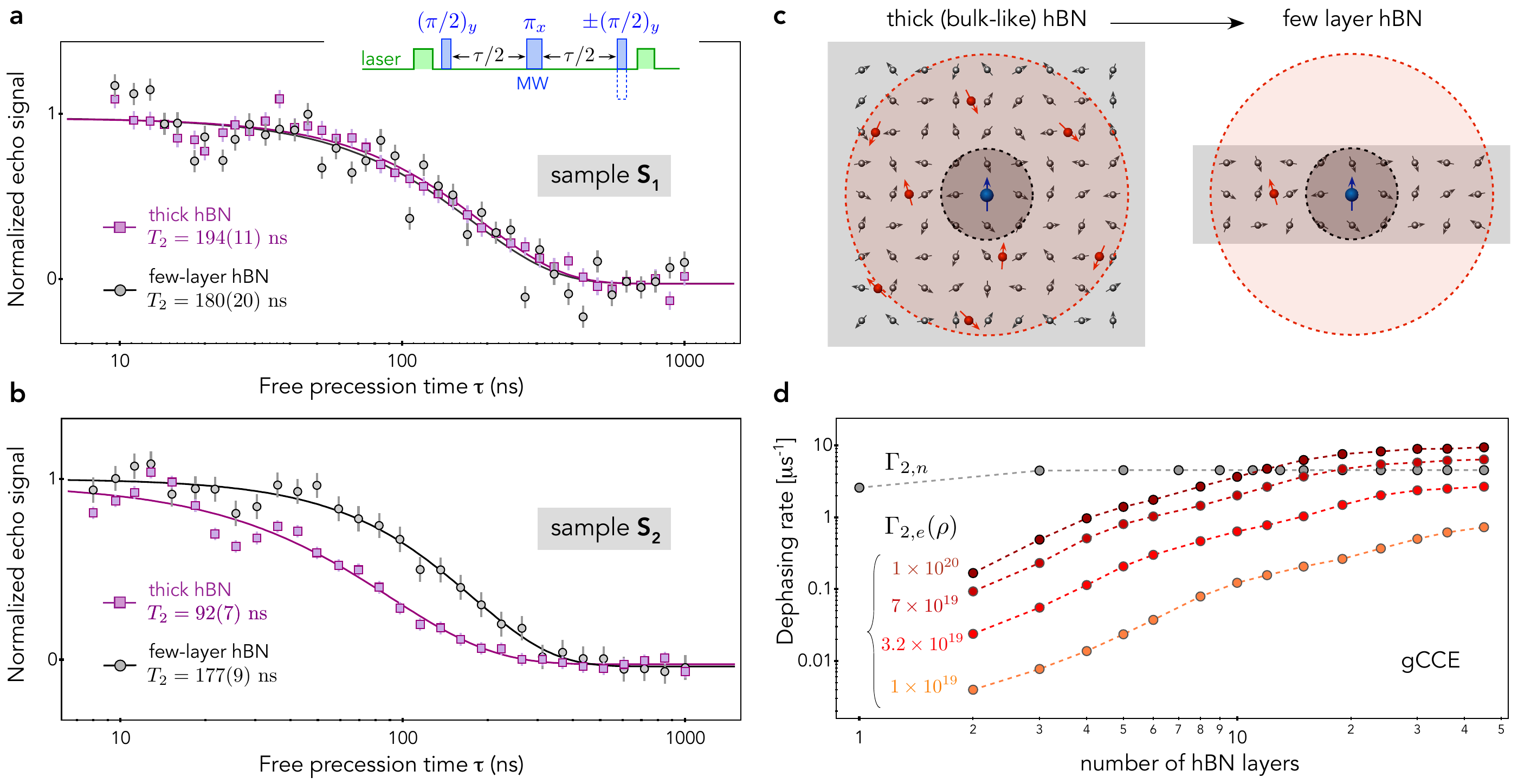}
  \caption{(a) Spin-echo decay of \VB centers in hBN flakes exfoliated from sample S$_1$ using a Hahn-echo sequence with a differential detection scheme (see inset). Purple (black) data points correspond to \VB centers embedded in a thick (few-layer) hBN flake. Solid lines are fits to the data with a stretched-exponential decay, yielding the spin coherence time $T_2$. (b) Same measurements performed on hBN flakes exfoliated from sample S$_2$. (c) Schematic illustration of the effective volumes in which electron spins (red) and nuclear spins (grey) contribute to the decoherence rates $\Gamma_{2,e}$ and $\Gamma_{2,n}$, respectively. For few-layer hBN flakes, $\Gamma_{2,e}$ decreases owing to the reduced number of fluctuating electron spins. (d) CCE simulations of $\Gamma_{2,n}$ and $\Gamma_{2,e}$ as a function of the number of hBN layers at $B = 10$~mT for a \VB center in the middle of the slab. $\Gamma_{2,e}$ is shown for a various density $\rho$ of spin-1/2 paramagnetic defects. $\Gamma_{2,n}$ is obtained using the methodology introduced in Ref.~\cite{Tarkanyi2026}. For hBN flakes thicker than a monolayer, $\Gamma_{2,n} \approx (220~\mathrm{ns})^{-1}$. }
  \label{fig3}
\end{figure*}

\indent We start by studying \VB centers embedded in hBN flakes exfoliated from sample S$_1$. A photoluminescence (PL) raster scan across a few-layer flake is shown in Fig.~2(b). It reveals a homogeneous and stable PL signal arising from a dense ensemble of \VB centers. The ODMR spectrum recorded from this ultrathin hBN flake under a weak external magnetic field shows two distinct groups of resonances, corresponding to electron-spin transitions between the $m_s=0$ and $m_s=\pm1$ sublevels of the spin-triplet ground state of the \VB center [Fig.~2(c)]. The characteristic four-line structure of each resonance group results from the hyperfine interaction with the three $^{15}$N nuclei ($I=1/2$) occupying the first-neighbor lattice sites of the \VB center, while the linewidth of each hyperfine line ($\sim40$~MHz) is mainly determined by the interaction with the six $^{10}$B nuclei occupying the second-neighbor lattice sites [Fig.~2(a)]~\cite{Gong2024,Clua2023}. These first measurements confirm that the spin-dependent optical response of \VB centers is fully preserved in few-layer hBN flakes, {\it i.e.} at nanoscale distances from the surface. \\
\indent We now turn to measurements of the spin coherence time $T_2$. To this end, a microwave excitation is set on resonance with one hyperfine line, and we apply a spin-echo sequence with a differential detection scheme, for which the phase of the final microwave $\pi/2$ pulse is alternatively switched by $180^{\circ}$ [see inset in Fig.~3(a)]. This approach suppresses spin-independent PL contributions to the optically detected spin-echo signal, thereby improving the reliability of the measurement~\cite{Gong2023NatCom}. The microwave pulse length was determined by recording Rabi oscillations, yielding a typical $\pi$ pulse duration of $\sim 10$~ns for all the experiments described below. For reference, we first record the spin-echo decay for an ensemble of \VB centers embedded in a thick (bulk-like) hBN flake exfoliated from sample S$_1$ [Fig.~3(a)]. Fitting the data with a stretched exponential function yields a spin coherence time $T_2 = 194(11)$~ns, which is closed to the upper limit set by fluctuations of the dense nuclear spin bath intrinsic to hBN~\cite{Tarkanyi2026,Lee2026}. We therefore conclude that decoherence induced by electron-spin impurities in the hBN lattice can be safely neglected in sample $S_1$, {\it i.e.} $\Gamma_{2,e} \ll \Gamma_{2,n}$. We next perform the same measurement for \VB centers hosted in a few-layer hBN flake. The resulting spin-echo decay is very similar to that measured in the thick flake, with a spin coherence time $T_2=180(20)$~ns [Fig.~3(a)]. This result demonstrates that the spin coherence of \VB center ensembles is not degraded in ultrathin hBN flakes, despite the nanoscale proximity of the crystal surface. Decoherence induced by surface-related magnetic noise can thus be neglected for \VB centers, {\it i.e.} $\Gamma_{2,s} \ll \Gamma_{2,n}$, even for few-layer hBN flakes. This robustness against surface-induced decoherence may be related to the intrinsically high quality of the hBN surface, which is atomically smooth and relatively free of dangling bonds and charge traps. Such surface properties are well established in graphene/hBN heterostructures, where they contribute to strongly reduced charge inhomogeneities and high carrier mobilities compared with graphene on conventional substrates~\cite{Dean2010}.\\
\indent To explore the effect of defect density on the spin coherence properties, the same measurements are then performed on hBN flakes exfoliated from sample S$_2$, which received a neutron irradiation dose ten times higher than that used for sample S$_1$. The spin-echo decay recorded from a bulk-like flake reveals significantly faster decoherence, with $T_2 = 92(7)$~ns [Fig.~3(b)]. This reduction in $T_2$ results from the magnetic noise produced by a bath of irradiation-induced paramagnetic defects~\cite{haykal2021decoherence,Lacaze2026}, including \VB centers and dark spin-$1/2$ defects~\cite{Toledo_2020,PhysRevB.98.155203}, whose concentration increases with the neutron irradiation dose. Considering that $\Gamma_{2,n}=(220~\mathrm{ns})^{-1}$ and neglecting surface-related decoherence processes, Eq.~(\ref{eq1}) yields $\Gamma_{2,e}=(160^{+20}_{-30}~\mathrm{ns})^{-1}$ for a thick, bulk-like hBN flake exfoliated from sample $S_2$. Turning to a few-layer hBN flake, the spin-echo decay reveals a striking twofold increase in the spin coherence time, reaching $T_2 = 177(9)$~ns. Following the same procedure as for the bulk-like flake, we estimate an electron-spin-induced decoherence rate of $\Gamma_{2,e}=(900^{+300}_{-200}$~ns$)^{-1}$ for the few-layer hBN flake. Remarkably, reducing the hBN thickness therefore does not degrade the spin coherence, but instead results in a substantial reduction of the electron-spin-induced decoherence rate.\\
\indent Qualitatively, this effect can be simply understood by considering the finite volume of the spin bath surrounding each \VB center. Although the density of irradiation-induced paramagnetic defects is expected to remain approximately unchanged upon reducing the hBN thickness, the total number of electron spins surrounding a \VB center decreases as the crystal becomes thinner [Fig.~3(c)]. As a result, fewer electron spins contribute to the magnetic noise experienced by the \VB center, leading to a reduced electron-spin-induced decoherence rate. We stress that this quenching of the electron-spin bath in the few-layer limit is only possible because no additional decoherence arises from the proximity to the surface.\\
\indent To support this qualitative discussion, we performed second-order generalized cluster-correlation expansion (gCCE-2)~\cite{PhysRevB.78.085315,PRXQuantum.2.010311} simulations of the spin-echo decay of a \VB center at low magnetic field ($B_z=10$~mT, see SI). The key quantity is the spatial extent of the spin bath that produces the relevant magnetic noise [Fig. 3(c)]. For the nuclear spin bath, the noise at low magnetic fields is dominated by the boron nuclei located in the two hBN layers immediately above and below the \VB center~\cite{Tarkanyi2026}. Accordingly, $\Gamma_{2,n}$ remains essentially unchanged down to the few-layer regime and only decreases when both adjacent hBN layers are removed, corresponding to the monolayer limit~\cite{Florez2026} [see Fig. 3(d)]. The nuclear spin bath can therefore only be quenched in the monolayer limit, and remains unaffected in few layer hBN flakes studied here. This is consistent with the nearly identical $T_2$ values measured in thick and few-layer flakes of sample S$_1$, in which spin coherence is mainly  limited by the fluctuations of the nuclear spin bath. \\
\indent The impact of the electron spin bath, modeled here as an ensemble of spin-$1/2$ paramagnetic defects [see SI], exhibits a markedly different dependence on hBN thickness. Indeed, the numerical simulations show that $\Gamma_{2,e}$ starts to decrease when the flake becomes thinner than the diameter $2r_{3\rm{D}}$ of the effective electron spin bath in bulk samples [Fig. 3(c,d)]. We find $r_{3\rm{D}} \approx \rho^{-1/3}$, where $\rho$ is the density of paramagnetic defects, {\it i.e.} $2r_{3\rm{D}} \sim 20$~nm and 4 nm for $\rho = 1 \times 10^{18}$~cm$^{-3}$ and $1\times 10^{20}$~cm$^{-3}$, respectively. The nuclear- and electron-spin-induced decoherence channels are thus characterized by very different length scales. In flakes thinner than $2r_{3\rm{D}}$ but thicker than a monolayer, the electron-spin contribution is suppressed whereas the nuclear-spin contribution remains essentially unchanged. This is precisely the regime probed in few-layer flakes from sample S$_2$. In our simulations, the rate $\Gamma_{2,e} \approx (160 \ {\rm ns})^{-1}$ obtained for the bulk-like flake of sample S$_2$ corresponds to a density of spin-1/2 paramagnetic defects $\rho\approx 7  \times 10^{19}$~cm$^{-3}$. At this density, the simulations yield $\Gamma_{2,e} \approx (0.7-2 \ \mu$s)$^{-1}$ for a  4- to 7-layer hBN flake [Fig.~3(d)]. This prediction is consistent, within the large experimental uncertainty, with the measured reduction in $\Gamma_{2,e}$ for ultrathin flakes. 

\begin{figure}[t]
  \centering
  \includegraphics[width = 8.7cm]{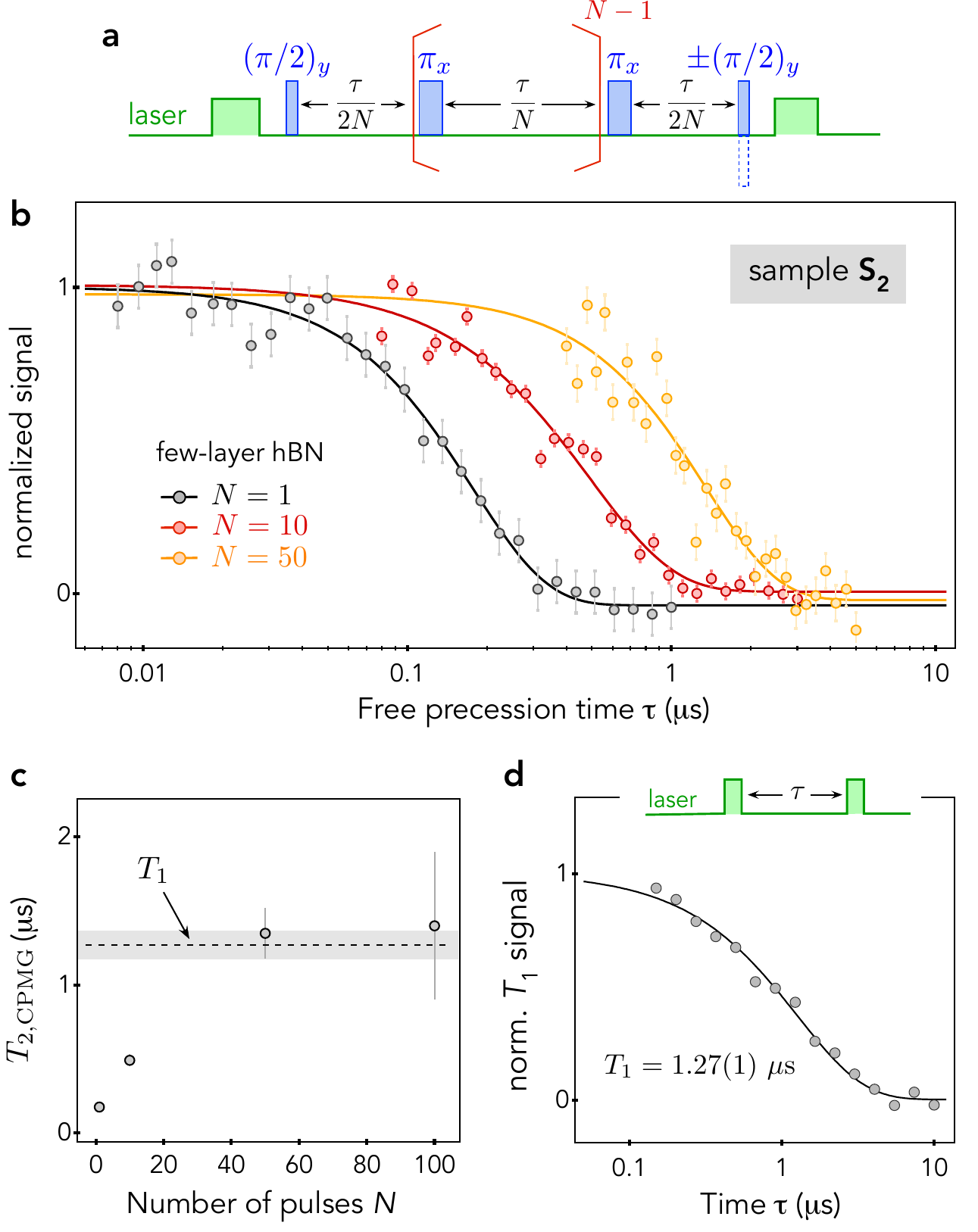}
  \caption{(a) CPMG pulse sequence. (b) Spin coherence decay of \VB centers embedded in a few-layer hBN flake exfoliated from sample S$_2$, measured for $N=1$, $10$, and $50$. Solid lines are fits to the data with a stretched-exponential decay, yielding $T_{2,\mathrm{CPMG}}$. (c) Dependence of $T_{2,\mathrm{CPMG}}$ on the number $N$ of refocusing $\pi$ pulses. The dashed line indicates the value of $T_1$. (d) Spin relaxation curve recorded using the experimental sequence shown in the inset. The solid line is a fit to the data with an exponential decay.}
  \label{fig4}
\end{figure}

\indent To further extend the spin coherence time, we next apply dynamical decoupling using a Carr--Purcell--Meiboom--Gill (CPMG) sequence [Fig.~4(a)]. As the number $N$ of refocusing $\pi$ pulses increases, low-frequency magnetic noise is progressively suppressed, resulting in longer spin coherence times [Fig.~4(b)]. For $N=50$, we reach $T_{2,{\rm CPMG}} \approx 1.3~\mu$s for \VB centers embedded in the few-layer hBN flake exfoliated from sample S$_2$, representing nearly an order-of-magnitude improvement over the Hahn-echo value ($N=1$). For larger values of $N$, the contrast of the spin decay is significantly reduced with no further improvement of the coherence time [Fig.~4(c)]. In this regime, the decay becomes limited by the longitudinal spin relaxation time $T_1$ of the \VB centers. 
This is confirmed by a measurement of $T_1$ using a conventional all-optical pulse sequence, in which the electron spin is first polarized by optical pumping, allowed to relax for a variable duration $\tau$, and subsequently read out optically. The resulting spin relaxation curve is shown in Fig.~4(d). A monoexponential fit yields $T_1=1.27(1)$~$\mu$s, accounting for the saturation of the spin coherence time observed under dynamical decoupling. We note that this value is much shorter than those commonly obtained for \VB centers in bulk-like hBN flakes under ambient conditions. Such a reduction in $T_1$ has previously been identified as a characteristic feature of \VB centers in ultrathin hBN flakes~\cite{DurandPRL2023}, although its microscopic origin remains unclear. Possible explanations include thermally activated surface magnetic noise in the GHz range or modifications of the spin-phonon relaxation process near the monolayer limit. Consistent with this picture, measurements at low temperatures have shown that $T_1$ can reach the millisecond range for \VB centers in ultrathin hBN flakes~\cite{DurandPRL2023}. 

\indent In conclusion, we have demonstrated that the spin coherence of \VB centers is preserved in atomically thin hBN flakes, challenging the common assumption that surface proximity inherently degrades the coherence of solid-state point defects. Moreover, in samples with high defect densities, reducing the hBN thickness can even enhance spin coherence by suppressing electron-spin-induced decoherence channels. Although this improvement is ultimately limited by decoherence induced by the nuclear spin bath, two complementary approaches could help overcome this constraint. On the one hand, recent theoretical studies predict that sufficiently strong magnetic fields ($>0.5$~T) can extend the spin-echo coherence time up to $T_2\sim 20~\mu$s by suppressing nuclear spin bath fluctuations~\cite{Tarkanyi2026,Lee2026}. Fully exploiting this benefit would, however, require low-temperature operation to increase $T_1$ and prevent longitudinal relaxation from limiting the achievable coherence time. On the other hand, recently discovered spin defects in nuclear-spin-free van der Waals materials could offer an alternative route to eliminating the nuclear-spin contribution to decoherence~\cite{Liu2025,Vaidya2025}. Combining these approaches with the thickness-dependent suppression of electron-spin-induced decoherence demonstrated here could pave the way toward substantially longer spin coherence times in atomically thin quantum sensors.\\

\noindent {\it Acknowledgements} - We acknowledge L. Digout for experimental assistance during the early stages of the project, as well as N. Yao and W. Lee for helpful discussions. This work was supported by the Agence Nationale de la Recherche through the program ESR/EquipEx+ 2DMAG (grant number ANR-21-ESRE-0025) and the project Qfoil (ANR-23-QUAC-0003), a joined program of the United States National Science Foundation and the Agence Nationale de la Recherche (award number 2413808 - ANR/NSF/QISE), the Institute for Quantum Technologies in Occitanie and QuantEdu France. Neutron irradiation of the hexagonal boron nitride crystals at the Ohio State University was supported by the U.S. Department of Energy, Office of Nuclear Energy under DOE Idaho Operations Office Contract DE-AC07- 05ID14517 as part of a Nuclear Science User Facilities award (24-4911 DOI: 10.46936/NSUF/60019037) and (23-4683 DOI 10.46936/NSUF/60019038). The computations were enabled by resources provided by the National Academic Infrastructure for Supercomputing in Sweden (NAISS) and the Swedish National Infrastructure for Computing (SNIC) at NSC, partially funded by the Swedish Research Council through grant agreements no. 2022-06725 and no. 2018-05973.


\begin{thebibliography}{47}%
\makeatletter
\providecommand \@ifxundefined [1]{%
 \@ifx{#1\undefined}
}%
\providecommand \@ifnum [1]{%
 \ifnum #1\expandafter \@firstoftwo
 \else \expandafter \@secondoftwo
 \fi
}%
\providecommand \@ifx [1]{%
 \ifx #1\expandafter \@firstoftwo
 \else \expandafter \@secondoftwo
 \fi
}%
\providecommand \natexlab [1]{#1}%
\providecommand \enquote  [1]{``#1''}%
\providecommand \bibnamefont  [1]{#1}%
\providecommand \bibfnamefont [1]{#1}%
\providecommand \citenamefont [1]{#1}%
\providecommand \href@noop [0]{\@secondoftwo}%
\providecommand \href [0]{\begingroup \@sanitize@url \@href}%
\providecommand \@href[1]{\@@startlink{#1}\@@href}%
\providecommand \@@href[1]{\endgroup#1\@@endlink}%
\providecommand \@sanitize@url [0]{\catcode `\\12\catcode `\$12\catcode
  `\&12\catcode `\#12\catcode `\^12\catcode `\_12\catcode `\%12\relax}%
\providecommand \@@startlink[1]{}%
\providecommand \@@endlink[0]{}%
\providecommand \url  [0]{\begingroup\@sanitize@url \@url }%
\providecommand \@url [1]{\endgroup\@href {#1}{\urlprefix }}%
\providecommand \urlprefix  [0]{URL }%
\providecommand \Eprint [0]{\href }%
\providecommand \doibase [0]{http://dx.doi.org/}%
\providecommand \selectlanguage [0]{\@gobble}%
\providecommand \bibinfo  [0]{\@secondoftwo}%
\providecommand \bibfield  [0]{\@secondoftwo}%
\providecommand \translation [1]{[#1]}%
\providecommand \BibitemOpen [0]{}%
\providecommand \bibitemStop [0]{}%
\providecommand \bibitemNoStop [0]{.\EOS\space}%
\providecommand \EOS [0]{\spacefactor3000\relax}%
\providecommand \BibitemShut  [1]{\csname bibitem#1\endcsname}%
\let\auto@bib@innerbib\@empty
\bibitem [{\citenamefont {Vaidya}\ \emph {et~al.}(2023)\citenamefont {Vaidya},
  \citenamefont {Gao}, \citenamefont {Dikshit}, \citenamefont {Aharonovich},\
  and\ \citenamefont {Li}}]{ReviewTongCanLi}%
  \BibitemOpen
  \bibfield  {author} {\bibinfo {author} {\bibfnamefont {Sumukh}\ \bibnamefont
  {Vaidya}}, \bibinfo {author} {\bibfnamefont {Xingyu}\ \bibnamefont {Gao}},
  \bibinfo {author} {\bibfnamefont {Saakshi}\ \bibnamefont {Dikshit}}, \bibinfo
  {author} {\bibfnamefont {Igor}\ \bibnamefont {Aharonovich}}, \ and\ \bibinfo
  {author} {\bibfnamefont {Tongcang}\ \bibnamefont {Li}},\ }\bibfield  {title}
  {\enquote {\bibinfo {title} {Quantum sensing and imaging with spin defects in
  hexagonal boron nitride},}\ }\href
  {https://doi.org/10.1080/23746149.2023.2206049} {\bibfield  {journal}
  {\bibinfo  {journal} {Advances in Physics: X}\ }\textbf {\bibinfo {volume}
  {8}},\ \bibinfo {pages} {2206049} (\bibinfo {year} {2023})}\BibitemShut
  {NoStop}%
\bibitem [{\citenamefont {Vogl}\ \emph {et~al.}(2026)\citenamefont {Vogl},
  \citenamefont {Ivády}, \citenamefont {Luxmoore},\ and\ \citenamefont
  {Stern}}]{Vogl2026}%
  \BibitemOpen
  \bibfield  {author} {\bibinfo {author} {\bibfnamefont {Tobias}\ \bibnamefont
  {Vogl}}, \bibinfo {author} {\bibfnamefont {Viktor}\ \bibnamefont {Ivády}},
  \bibinfo {author} {\bibfnamefont {Isaac~J}\ \bibnamefont {Luxmoore}}, \ and\
  \bibinfo {author} {\bibfnamefont {Hannah~L}\ \bibnamefont {Stern}},\
  }\bibfield  {title} {\enquote {\bibinfo {title} {Defects in hexagonal boron
  nitride for quantum technologies: a perspective},}\ }\href
  {https://doi.org/10.1088/2053-1583/ae566e} {\bibfield  {journal} {\bibinfo
  {journal} {2D Materials}\ }\textbf {\bibinfo {volume} {13}},\ \bibinfo
  {pages} {023001} (\bibinfo {year} {2026})}\BibitemShut {NoStop}%
\bibitem [{\citenamefont {Gottscholl}\ \emph {et~al.}(2020)\citenamefont
  {Gottscholl}, \citenamefont {Kianinia}, \citenamefont {Soltamov},
  \citenamefont {Orlinskii}, \citenamefont {Mamin}, \citenamefont {Bradac},
  \citenamefont {Kasper}, \citenamefont {Krambrock}, \citenamefont {Sperlich},
  \citenamefont {Toth}, \citenamefont {Aharonovich},\ and\ \citenamefont
  {Dyakonov}}]{Gottscholl2020}%
  \BibitemOpen
  \bibfield  {author} {\bibinfo {author} {\bibfnamefont {Andreas}\ \bibnamefont
  {Gottscholl}}, \bibinfo {author} {\bibfnamefont {Mehran}\ \bibnamefont
  {Kianinia}}, \bibinfo {author} {\bibfnamefont {Victor}\ \bibnamefont
  {Soltamov}}, \bibinfo {author} {\bibfnamefont {Sergei}\ \bibnamefont
  {Orlinskii}}, \bibinfo {author} {\bibfnamefont {Georgy}\ \bibnamefont
  {Mamin}}, \bibinfo {author} {\bibfnamefont {Carlo}\ \bibnamefont {Bradac}},
  \bibinfo {author} {\bibfnamefont {Christian}\ \bibnamefont {Kasper}},
  \bibinfo {author} {\bibfnamefont {Klaus}\ \bibnamefont {Krambrock}}, \bibinfo
  {author} {\bibfnamefont {Andreas}\ \bibnamefont {Sperlich}}, \bibinfo
  {author} {\bibfnamefont {Milos}\ \bibnamefont {Toth}}, \bibinfo {author}
  {\bibfnamefont {Igor}\ \bibnamefont {Aharonovich}}, \ and\ \bibinfo {author}
  {\bibfnamefont {Vladimir}\ \bibnamefont {Dyakonov}},\ }\bibfield  {title}
  {\enquote {\bibinfo {title} {Initialization and read-out of intrinsic spin
  defects in a van der Waals crystal at room temperature},}\ }\href {\doibase
  10.1038/s41563-020-0619-6} {\bibfield  {journal} {\bibinfo  {journal} {Nature
  Materials}\ }\textbf {\bibinfo {volume} {19}},\ \bibinfo {pages} {540--545}
  (\bibinfo {year} {2020})}\BibitemShut {NoStop}%
\bibitem [{\citenamefont {Huang}\ \emph {et~al.}(2022)\citenamefont {Huang},
  \citenamefont {Zhou}, \citenamefont {Chen}, \citenamefont {Lu}, \citenamefont
  {McLaughlin}, \citenamefont {Li}, \citenamefont {Alghamdi}, \citenamefont
  {Djugba}, \citenamefont {Shi}, \citenamefont {Wang},\ and\ \citenamefont
  {Du}}]{Du2021}%
  \BibitemOpen
  \bibfield  {author} {\bibinfo {author} {\bibfnamefont {Mengqi}\ \bibnamefont
  {Huang}}, \bibinfo {author} {\bibfnamefont {Jingcheng}\ \bibnamefont {Zhou}},
  \bibinfo {author} {\bibfnamefont {Di}~\bibnamefont {Chen}}, \bibinfo {author}
  {\bibfnamefont {Hanyi}\ \bibnamefont {Lu}}, \bibinfo {author} {\bibfnamefont
  {Nathan~J.}\ \bibnamefont {McLaughlin}}, \bibinfo {author} {\bibfnamefont
  {Senlei}\ \bibnamefont {Li}}, \bibinfo {author} {\bibfnamefont {Mohammed}\
  \bibnamefont {Alghamdi}}, \bibinfo {author} {\bibfnamefont {Dziga}\
  \bibnamefont {Djugba}}, \bibinfo {author} {\bibfnamefont {Jing}\ \bibnamefont
  {Shi}}, \bibinfo {author} {\bibfnamefont {Hailong}\ \bibnamefont {Wang}}, \
  and\ \bibinfo {author} {\bibfnamefont {Chunhui~Rita}\ \bibnamefont {Du}},\
  }\bibfield  {title} {\enquote {\bibinfo {title} {Wide field imaging of van
  der Waals ferromagnet Fe$_3$GeTe$_2$ by spin defects in hexagonal boron nitride},}\
  }\href {https://doi.org/10.1038/s41467-022-33016-2} {\bibfield  {journal}
  {\bibinfo  {journal} {Nature Communications}\ }\textbf {\bibinfo {volume}
  {13}},\ \bibinfo {pages} {5369} (\bibinfo {year} {2022})}\BibitemShut
  {NoStop}%
\bibitem [{\citenamefont {Kumar}\ \emph {et~al.}(2022)\citenamefont {Kumar},
  \citenamefont {Fabre}, \citenamefont {Durand}, \citenamefont {Clua-Provost},
  \citenamefont {Li}, \citenamefont {Edgar}, \citenamefont {Rougemaille},
  \citenamefont {Coraux}, \citenamefont {Marie}, \citenamefont {Renucci},
  \citenamefont {Robert}, \citenamefont {Robert-Philip}, \citenamefont {Gil},
  \citenamefont {Cassabois}, \citenamefont {Finco},\ and\ \citenamefont
  {Jacques}}]{PhysRevApplied.18.L061002}%
  \BibitemOpen
  \bibfield  {author} {\bibinfo {author} {\bibfnamefont {P.}~\bibnamefont
  {Kumar}}, \bibinfo {author} {\bibfnamefont {F.}~\bibnamefont {Fabre}},
  \bibinfo {author} {\bibfnamefont {A.}~\bibnamefont {Durand}}, \bibinfo
  {author} {\bibfnamefont {T.}~\bibnamefont {Clua-Provost}}, \bibinfo {author}
  {\bibfnamefont {J.}~\bibnamefont {Li}}, \bibinfo {author} {\bibfnamefont
  {J.H.}\ \bibnamefont {Edgar}}, \bibinfo {author} {\bibfnamefont
  {N.}~\bibnamefont {Rougemaille}}, \bibinfo {author} {\bibfnamefont
  {J.}~\bibnamefont {Coraux}}, \bibinfo {author} {\bibfnamefont
  {X.}~\bibnamefont {Marie}}, \bibinfo {author} {\bibfnamefont
  {P.}~\bibnamefont {Renucci}}, \bibinfo {author} {\bibfnamefont
  {C.}~\bibnamefont {Robert}}, \bibinfo {author} {\bibfnamefont
  {I.}~\bibnamefont {Robert-Philip}}, \bibinfo {author} {\bibfnamefont
  {B.}~\bibnamefont {Gil}}, \bibinfo {author} {\bibfnamefont {G.}~\bibnamefont
  {Cassabois}}, \bibinfo {author} {\bibfnamefont {A.}~\bibnamefont {Finco}}, \
  and\ \bibinfo {author} {\bibfnamefont {V.}~\bibnamefont {Jacques}},\
  }\bibfield  {title} {\enquote {\bibinfo {title} {Magnetic imaging with spin
  defects in hexagonal boron nitride},}\ }\href
  {https://link.aps.org/doi/10.1103/PhysRevApplied.18.L061002} {\bibfield
  {journal} {\bibinfo  {journal} {Phys. Rev. Appl.}\ }\textbf {\bibinfo
  {volume} {18}},\ \bibinfo {pages} {L061002} (\bibinfo {year}
  {2022})}\BibitemShut {NoStop}%
\bibitem [{\citenamefont {Healey}\ \emph {et~al.}(2023)\citenamefont {Healey},
  \citenamefont {Scholten}, \citenamefont {Yang}, \citenamefont {Scott},
  \citenamefont {Abrahams}, \citenamefont {Robertson}, \citenamefont {Hou},
  \citenamefont {Guo}, \citenamefont {Rahman}, \citenamefont {Lu},
  \citenamefont {Kianinia}, \citenamefont {Aharonovich},\ and\ \citenamefont
  {Tetienne}}]{Tetienne2023}%
  \BibitemOpen
  \bibfield  {author} {\bibinfo {author} {\bibfnamefont {A.~J.}\ \bibnamefont
  {Healey}}, \bibinfo {author} {\bibfnamefont {S.~C.}\ \bibnamefont
  {Scholten}}, \bibinfo {author} {\bibfnamefont {T.}~\bibnamefont {Yang}},
  \bibinfo {author} {\bibfnamefont {J.~A.}\ \bibnamefont {Scott}}, \bibinfo
  {author} {\bibfnamefont {G.~J.}\ \bibnamefont {Abrahams}}, \bibinfo {author}
  {\bibfnamefont {I.~O.}\ \bibnamefont {Robertson}}, \bibinfo {author}
  {\bibfnamefont {X.~F.}\ \bibnamefont {Hou}}, \bibinfo {author} {\bibfnamefont
  {Y.~F.}\ \bibnamefont {Guo}}, \bibinfo {author} {\bibfnamefont
  {S.}~\bibnamefont {Rahman}}, \bibinfo {author} {\bibfnamefont
  {Y.}~\bibnamefont {Lu}}, \bibinfo {author} {\bibfnamefont {M.}~\bibnamefont
  {Kianinia}}, \bibinfo {author} {\bibfnamefont {I.}~\bibnamefont
  {Aharonovich}}, \ and\ \bibinfo {author} {\bibfnamefont {J.~P.}\ \bibnamefont
  {Tetienne}},\ }\bibfield  {title} {\enquote {\bibinfo {title} {Quantum
  microscopy with van der Waals heterostructures},}\ }\href
  {https://doi.org/10.1038/s41567-022-01815-5} {\bibfield  {journal} {\bibinfo
  {journal} {Nature Physics}\ }\textbf {\bibinfo {volume} {19}},\ \bibinfo
  {pages} {87--91} (\bibinfo {year} {2023})}\BibitemShut {NoStop}%
\bibitem [{\citenamefont {Mu}\ \emph {et~al.}(2025)\citenamefont {Mu},
  \citenamefont {Frauni{\'e}}, \citenamefont {Durand}, \citenamefont
  {Cl{\'e}ment}, \citenamefont {Finco}, \citenamefont {Rouquette},
  \citenamefont {Hadj-Azzem}, \citenamefont {Rougemaille}, \citenamefont
  {Coraux}, \citenamefont {Li}, \citenamefont {Poirier}, \citenamefont {Edgar},
  \citenamefont {Gerber}, \citenamefont {Marie}, \citenamefont {Gil},
  \citenamefont {Cassabois}, \citenamefont {Robert},\ and\ \citenamefont
  {Jacques}}]{Mu2025}%
  \BibitemOpen
  \bibfield  {author} {\bibinfo {author} {\bibfnamefont {Z.}~\bibnamefont
  {Mu}}, \bibinfo {author} {\bibfnamefont {J.}~\bibnamefont {Frauni{\'e}}},
  \bibinfo {author} {\bibfnamefont {A.}~\bibnamefont {Durand}}, \bibinfo
  {author} {\bibfnamefont {S.}~\bibnamefont {Cl{\'e}ment}}, \bibinfo {author}
  {\bibfnamefont {A.}~\bibnamefont {Finco}}, \bibinfo {author} {\bibfnamefont
  {J.}~\bibnamefont {Rouquette}}, \bibinfo {author} {\bibfnamefont
  {A.}~\bibnamefont {Hadj-Azzem}}, \bibinfo {author} {\bibfnamefont
  {N.}~\bibnamefont {Rougemaille}}, \bibinfo {author} {\bibfnamefont
  {J.}~\bibnamefont {Coraux}}, \bibinfo {author} {\bibfnamefont
  {J.}~\bibnamefont {Li}}, \bibinfo {author} {\bibfnamefont {T.}~\bibnamefont
  {Poirier}}, \bibinfo {author} {\bibfnamefont {J.~H.}\ \bibnamefont {Edgar}},
  \bibinfo {author} {\bibfnamefont {I.~C.}\ \bibnamefont {Gerber}}, \bibinfo
  {author} {\bibfnamefont {X.}~\bibnamefont {Marie}}, \bibinfo {author}
  {\bibfnamefont {B.}~\bibnamefont {Gil}}, \bibinfo {author} {\bibfnamefont
  {G.}~\bibnamefont {Cassabois}}, \bibinfo {author} {\bibfnamefont
  {C.}~\bibnamefont {Robert}}, \ and\ \bibinfo {author} {\bibfnamefont
  {V.}~\bibnamefont {Jacques}},\ }\bibfield  {title} {\enquote {\bibinfo
  {title} {Magnetic imaging under high pressure with a spin-based quantum
  sensor integrated in a van der Waals heterostructure},}\ }\href
  {https://doi.org/10.1038/s41467-025-63580-2} {\bibfield  {journal} {\bibinfo
  {journal} {Nature Communications}\ }\textbf {\bibinfo {volume} {16}},\
  \bibinfo {pages} {8574} (\bibinfo {year} {2025})}\BibitemShut {NoStop}%
\bibitem [{\citenamefont {He}\ \emph {et~al.}(2025)\citenamefont {He},
  \citenamefont {Gong}, \citenamefont {Wang}, \citenamefont {Liu},
  \citenamefont {Hong}, \citenamefont {Zhang}, \citenamefont {Riofrio},
  \citenamefont {Rehfuss}, \citenamefont {Chen}, \citenamefont {Yao},
  \citenamefont {Poirier}, \citenamefont {Ye}, \citenamefont {Wang},
  \citenamefont {Ran}, \citenamefont {Edgar}, \citenamefont {Zhang},
  \citenamefont {Yao},\ and\ \citenamefont {Zu}}]{Harvard2025}%
  \BibitemOpen
  \bibfield  {author} {\bibinfo {author} {\bibfnamefont {Guanghui}\
  \bibnamefont {He}}, \bibinfo {author} {\bibfnamefont {Ruotian}\ \bibnamefont
  {Gong}}, \bibinfo {author} {\bibfnamefont {Zhipan}\ \bibnamefont {Wang}},
  \bibinfo {author} {\bibfnamefont {Zhongyuan}\ \bibnamefont {Liu}}, \bibinfo
  {author} {\bibfnamefont {Jeonghoon}\ \bibnamefont {Hong}}, \bibinfo {author}
  {\bibfnamefont {Tongxie}\ \bibnamefont {Zhang}}, \bibinfo {author}
  {\bibfnamefont {Ariana~L.}\ \bibnamefont {Riofrio}}, \bibinfo {author}
  {\bibfnamefont {Zackary}\ \bibnamefont {Rehfuss}}, \bibinfo {author}
  {\bibfnamefont {Mingfeng}\ \bibnamefont {Chen}}, \bibinfo {author}
  {\bibfnamefont {Changyu}\ \bibnamefont {Yao}}, \bibinfo {author}
  {\bibfnamefont {Thomas}\ \bibnamefont {Poirier}}, \bibinfo {author}
  {\bibfnamefont {Bingtian}\ \bibnamefont {Ye}}, \bibinfo {author}
  {\bibfnamefont {Xi}~\bibnamefont {Wang}}, \bibinfo {author} {\bibfnamefont
  {Sheng}\ \bibnamefont {Ran}}, \bibinfo {author} {\bibfnamefont {James~H.}\
  \bibnamefont {Edgar}}, \bibinfo {author} {\bibfnamefont {Shixiong}\
  \bibnamefont {Zhang}}, \bibinfo {author} {\bibfnamefont {Norman~Y.}\
  \bibnamefont {Yao}}, \ and\ \bibinfo {author} {\bibfnamefont {Chong}\
  \bibnamefont {Zu}},\ }\bibfield  {title} {\enquote {\bibinfo {title} {Probing
  stress and magnetism at high pressures with two-dimensional quantum
  sensors},}\ }\href {https://doi.org/10.1038/s41467-025-63535-7} {\bibfield
  {journal} {\bibinfo  {journal} {Nature Communications}\ }\textbf {\bibinfo
  {volume} {16}},\ \bibinfo {pages} {8162} (\bibinfo {year}
  {2025})}\BibitemShut {NoStop}%
\bibitem [{\citenamefont {Lyu}\ \emph {et~al.}(2022)\citenamefont {Lyu},
  \citenamefont {Tan}, \citenamefont {Wu}, \citenamefont {Zhang}, \citenamefont
  {Zhang}, \citenamefont {Mu}, \citenamefont {Z{\'u}{\~n}iga-P{\'e}rez},
  \citenamefont {Cai},\ and\ \citenamefont {Gao}}]{GaoStrain2022}%
  \BibitemOpen
  \bibfield  {author} {\bibinfo {author} {\bibfnamefont {Xiaodan}\ \bibnamefont
  {Lyu}}, \bibinfo {author} {\bibfnamefont {Qinghai}\ \bibnamefont {Tan}},
  \bibinfo {author} {\bibfnamefont {Lishu}\ \bibnamefont {Wu}}, \bibinfo
  {author} {\bibfnamefont {Chusheng}\ \bibnamefont {Zhang}}, \bibinfo {author}
  {\bibfnamefont {Zhaowei}\ \bibnamefont {Zhang}}, \bibinfo {author}
  {\bibfnamefont {Zhao}\ \bibnamefont {Mu}}, \bibinfo {author} {\bibfnamefont
  {Jes{\'u}s}\ \bibnamefont {Z{\'u}{\~n}iga-P{\'e}rez}}, \bibinfo {author}
  {\bibfnamefont {Hongbing}\ \bibnamefont {Cai}}, \ and\ \bibinfo {author}
  {\bibfnamefont {Weibo}\ \bibnamefont {Gao}},\ }\bibfield  {title} {\enquote
  {\bibinfo {title} {Strain quantum sensing with spin defects in hexagonal
  boron nitride},}\ }\href {https://doi.org/10.1021/acs.nanolett.2c01722}
  {\bibfield  {journal} {\bibinfo  {journal} {Nano Letters}\ }\textbf {\bibinfo
  {volume} {22}},\ \bibinfo {pages} {6553--6559} (\bibinfo {year}
  {2022})}\BibitemShut {NoStop}%
\bibitem [{\citenamefont {Mu}\ \emph {et~al.}(2026)\citenamefont {Mu},
  \citenamefont {Zhang}, \citenamefont {Fraunié}, \citenamefont {Robert},
  \citenamefont {Seine}, \citenamefont {Gil}, \citenamefont {Cassabois},\ and\
  \citenamefont {Jacques}}]{ZhaoStrain2026}%
  \BibitemOpen
  \bibfield  {author} {\bibinfo {author} {\bibfnamefont {Zhao}\ \bibnamefont
  {Mu}}, \bibinfo {author} {\bibfnamefont {Zhaowei}\ \bibnamefont {Zhang}},
  \bibinfo {author} {\bibfnamefont {Jules}\ \bibnamefont {Fraunié}}, \bibinfo
  {author} {\bibfnamefont {Cédric}\ \bibnamefont {Robert}}, \bibinfo {author}
  {\bibfnamefont {Grégory}\ \bibnamefont {Seine}}, \bibinfo {author}
  {\bibfnamefont {Bernard}\ \bibnamefont {Gil}}, \bibinfo {author}
  {\bibfnamefont {Guillaume}\ \bibnamefont {Cassabois}}, \ and\ \bibinfo
  {author} {\bibfnamefont {Vincent}\ \bibnamefont {Jacques}},\ }\bibfield
  {title} {\enquote {\bibinfo {title} {Spin defects in hexagonal boron nitride
  as 2D strain sensors},}\ }\href
  {https://advanced.onlinelibrary.wiley.com/doi/abs/10.1002/adfm.202530638}
  {\bibfield  {journal} {\bibinfo  {journal} {Advanced Functional Materials}\
  }\textbf {\bibinfo {volume} {36}},\ \bibinfo {pages} {e30638} (\bibinfo
  {year} {2026})}\BibitemShut {NoStop}%
\bibitem [{\citenamefont {Zhou}\ \emph
  {et~al.}(2024{\natexlab{a}})\citenamefont {Zhou}, \citenamefont {Lu},
  \citenamefont {Chen}, \citenamefont {Huang}, \citenamefont {Yan},
  \citenamefont {Al-matouq}, \citenamefont {Chang}, \citenamefont {Djugba},
  \citenamefont {Jiang}, \citenamefont {Wang},\ and\ \citenamefont
  {Du}}]{Rita2024}%
  \BibitemOpen
  \bibfield  {author} {\bibinfo {author} {\bibfnamefont {Jingcheng}\
  \bibnamefont {Zhou}}, \bibinfo {author} {\bibfnamefont {Hanyi}\ \bibnamefont
  {Lu}}, \bibinfo {author} {\bibfnamefont {Di}~\bibnamefont {Chen}}, \bibinfo
  {author} {\bibfnamefont {Mengqi}\ \bibnamefont {Huang}}, \bibinfo {author}
  {\bibfnamefont {Gerald~Q.}\ \bibnamefont {Yan}}, \bibinfo {author}
  {\bibfnamefont {Faris}\ \bibnamefont {Al-matouq}}, \bibinfo {author}
  {\bibfnamefont {Jiu}\ \bibnamefont {Chang}}, \bibinfo {author} {\bibfnamefont
  {Dziga}\ \bibnamefont {Djugba}}, \bibinfo {author} {\bibfnamefont {Zhigang}\
  \bibnamefont {Jiang}}, \bibinfo {author} {\bibfnamefont {Hailong}\
  \bibnamefont {Wang}}, \ and\ \bibinfo {author} {\bibfnamefont {Chunhui~Rita}\
  \bibnamefont {Du}},\ }\bibfield  {title} {\enquote {\bibinfo {title} {Sensing
  spin wave excitations by spin defects in few-layer-thick hexagonal boron
  nitride},}\ }\href {https://www.science.org/doi/abs/10.1126/sciadv.adk8495}
  {\bibfield  {journal} {\bibinfo  {journal} {Science Advances}\ }\textbf
  {\bibinfo {volume} {10}},\ \bibinfo {pages} {eadk8495} (\bibinfo {year}
  {2024}{\natexlab{a}})}\BibitemShut {NoStop}%
\bibitem [{\citenamefont {Zang}\ \emph {et~al.}(2025)\citenamefont {Zang},
  \citenamefont {Jiang}, \citenamefont {Guo}, \citenamefont {Liu},
  \citenamefont {Ma}, \citenamefont {Liu}, \citenamefont {Shan}, \citenamefont
  {Dong}, \citenamefont {Zhang}, \citenamefont {Tang}, \citenamefont {Chen},
  \citenamefont {Guo},\ and\ \citenamefont {Sun}}]{Zang2025}%
  \BibitemOpen
  \bibfield  {author} {\bibinfo {author} {\bibfnamefont {Han-Xiang}\
  \bibnamefont {Zang}}, \bibinfo {author} {\bibfnamefont {Wang}\ \bibnamefont
  {Jiang}}, \bibinfo {author} {\bibfnamefont {Nai-Jie}\ \bibnamefont {Guo}},
  \bibinfo {author} {\bibfnamefont {Yong}\ \bibnamefont {Liu}}, \bibinfo
  {author} {\bibfnamefont {Meng-Qi}\ \bibnamefont {Ma}}, \bibinfo {author}
  {\bibfnamefont {Zhi-Wei}\ \bibnamefont {Liu}}, \bibinfo {author}
  {\bibfnamefont {Long-Kun}\ \bibnamefont {Shan}}, \bibinfo {author}
  {\bibfnamefont {Yang}\ \bibnamefont {Dong}}, \bibinfo {author} {\bibfnamefont
  {Shao-Chun}\ \bibnamefont {Zhang}}, \bibinfo {author} {\bibfnamefont
  {Jian-Shun}\ \bibnamefont {Tang}}, \bibinfo {author} {\bibfnamefont
  {Xiang-Dong}\ \bibnamefont {Chen}}, \bibinfo {author} {\bibfnamefont
  {Guang-Can}\ \bibnamefont {Guo}}, \ and\ \bibinfo {author} {\bibfnamefont
  {Fang-Wen}\ \bibnamefont {Sun}},\ }\bibfield  {title} {\enquote {\bibinfo
  {title} {Detecting and imaging of magnons at nanoscale with van der Waals
  quantum sensor},}\ }\href
  {https://advanced.onlinelibrary.wiley.com/doi/abs/10.1002/adfm.202412166}
  {\bibfield  {journal} {\bibinfo  {journal} {Advanced Functional Materials}\
  }\textbf {\bibinfo {volume} {35}},\ \bibinfo {pages} {2412166} (\bibinfo
  {year} {2025})}\BibitemShut {NoStop}%
\bibitem [{\citenamefont {Ma{\~n}as-Valero}\ \emph {et~al.}(2026)\citenamefont
  {Ma{\~n}as-Valero}, \citenamefont {Doedes}, \citenamefont {Bondarenko},
  \citenamefont {Borst}, \citenamefont {Kurdi}, \citenamefont {Poirier},
  \citenamefont {Edgar}, \citenamefont {Jacques}, \citenamefont {Blanter},\
  and\ \citenamefont {van~der Sar}}]{Toeno26}%
  \BibitemOpen
  \bibfield  {author} {\bibinfo {author} {\bibfnamefont {Samuel}\ \bibnamefont
  {Ma{\~n}as-Valero}}, \bibinfo {author} {\bibfnamefont {Yasmin~C.}\
  \bibnamefont {Doedes}}, \bibinfo {author} {\bibfnamefont {Artem}\
  \bibnamefont {Bondarenko}}, \bibinfo {author} {\bibfnamefont {Michael}\
  \bibnamefont {Borst}}, \bibinfo {author} {\bibfnamefont {Samer}\ \bibnamefont
  {Kurdi}}, \bibinfo {author} {\bibfnamefont {Thomas}\ \bibnamefont {Poirier}},
  \bibinfo {author} {\bibfnamefont {James~H.}\ \bibnamefont {Edgar}}, \bibinfo
  {author} {\bibfnamefont {Vincent}\ \bibnamefont {Jacques}}, \bibinfo {author}
  {\bibfnamefont {Yaroslav~M.}\ \bibnamefont {Blanter}}, \ and\ \bibinfo
  {author} {\bibfnamefont {Toeno}\ \bibnamefont {van~der Sar}},\ }\bibfield
  {title} {\enquote {\bibinfo {title} {Isofrequency spin-wave imaging using
  color center magnetometry for magnon spintronics},}\ }\href
  {https://doi.org/10.1038/s41467-025-67056-1} {\bibfield  {journal} {\bibinfo
  {journal} {Nature Communications}\ }\textbf {\bibinfo {volume} {17}},\
  \bibinfo {pages} {379} (\bibinfo {year} {2026})}\BibitemShut {NoStop}%
\bibitem [{\citenamefont {Robertson}\ \emph {et~al.}(2023)\citenamefont
  {Robertson}, \citenamefont {Scholten}, \citenamefont {Singh}, \citenamefont
  {Healey}, \citenamefont {Meneses}, \citenamefont {Reineck}, \citenamefont
  {Abe}, \citenamefont {Ohshima}, \citenamefont {Kianinia}, \citenamefont
  {Aharonovich},\ and\ \citenamefont {Tetienne}}]{robertson_detection_2023}%
  \BibitemOpen
  \bibfield  {author} {\bibinfo {author} {\bibfnamefont {Islay~O.}\
  \bibnamefont {Robertson}}, \bibinfo {author} {\bibfnamefont {Sam~C.}\
  \bibnamefont {Scholten}}, \bibinfo {author} {\bibfnamefont {Priya}\
  \bibnamefont {Singh}}, \bibinfo {author} {\bibfnamefont {Alexander~J.}\
  \bibnamefont {Healey}}, \bibinfo {author} {\bibfnamefont {Fernando}\
  \bibnamefont {Meneses}}, \bibinfo {author} {\bibfnamefont {Philipp}\
  \bibnamefont {Reineck}}, \bibinfo {author} {\bibfnamefont {Hiroshi}\
  \bibnamefont {Abe}}, \bibinfo {author} {\bibfnamefont {Takeshi}\ \bibnamefont
  {Ohshima}}, \bibinfo {author} {\bibfnamefont {Mehran}\ \bibnamefont
  {Kianinia}}, \bibinfo {author} {\bibfnamefont {Igor}\ \bibnamefont
  {Aharonovich}}, \ and\ \bibinfo {author} {\bibfnamefont {Jean-Philippe}\
  \bibnamefont {Tetienne}},\ }\bibfield  {title} {\enquote {\bibinfo {title}
  {Detection of paramagnetic spins with an ultrathin van der Waals quantum
  sensor},}\ }\href {https://doi.org/10.1021/acsnano.3c01678} {\bibfield
  {journal} {\bibinfo  {journal} {ACS Nano}\ }\textbf {\bibinfo {volume}
  {17}},\ \bibinfo {pages} {13408--13417} (\bibinfo {year} {2023})}\BibitemShut
  {NoStop}%
\bibitem [{\citenamefont {Gao}\ \emph {et~al.}(2023)\citenamefont {Gao},
  \citenamefont {Vaidya}, \citenamefont {Ju}, \citenamefont {Dikshit},
  \citenamefont {Shen}, \citenamefont {Chen},\ and\ \citenamefont
  {Li}}]{gao_quantum_2023}%
  \BibitemOpen
  \bibfield  {author} {\bibinfo {author} {\bibfnamefont {Xingyu}\ \bibnamefont
  {Gao}}, \bibinfo {author} {\bibfnamefont {Sumukh}\ \bibnamefont {Vaidya}},
  \bibinfo {author} {\bibfnamefont {Peng}\ \bibnamefont {Ju}}, \bibinfo
  {author} {\bibfnamefont {Saakshi}\ \bibnamefont {Dikshit}}, \bibinfo {author}
  {\bibfnamefont {Kunhong}\ \bibnamefont {Shen}}, \bibinfo {author}
  {\bibfnamefont {Yong~P.}\ \bibnamefont {Chen}}, \ and\ \bibinfo {author}
  {\bibfnamefont {Tongcang}\ \bibnamefont {Li}},\ }\bibfield  {title} {\enquote
  {\bibinfo {title} {Quantum sensing of paramagnetic spins in liquids with spin
  qubits in hexagonal boron nitride},}\ }\href
  {https://doi.org/10.1021/acsphotonics.3c00621} {\bibfield  {journal}
  {\bibinfo  {journal} {ACS Photonics}\ }\textbf {\bibinfo {volume} {10}},\
  \bibinfo {pages} {2894--2900} (\bibinfo {year} {2023})}\BibitemShut {NoStop}%
\bibitem [{\citenamefont {Degen}\ \emph {et~al.}(2017)\citenamefont {Degen},
  \citenamefont {Reinhard},\ and\ \citenamefont
  {Cappellaro}}]{RevModPhys.89.035002}%
  \BibitemOpen
  \bibfield  {author} {\bibinfo {author} {\bibfnamefont {C.~L.}\ \bibnamefont
  {Degen}}, \bibinfo {author} {\bibfnamefont {F.}~\bibnamefont {Reinhard}}, \
  and\ \bibinfo {author} {\bibfnamefont {P.}~\bibnamefont {Cappellaro}},\
  }\bibfield  {title} {\enquote {\bibinfo {title} {Quantum sensing},}\ }\href
  {\doibase 10.1103/RevModPhys.89.035002} {\bibfield  {journal} {\bibinfo
  {journal} {Rev. Mod. Phys.}\ }\textbf {\bibinfo {volume} {89}},\ \bibinfo
  {pages} {035002} (\bibinfo {year} {2017})}\BibitemShut {NoStop}%
\bibitem [{\citenamefont {Daly}\ \emph {et~al.}(2025)\citenamefont {Daly},
  \citenamefont {Reed}, \citenamefont {DeVience}, \citenamefont {Yin},
  \citenamefont {Cremer}, \citenamefont {Beling}, \citenamefont {Blanchard},\
  and\ \citenamefont {Walsworth}}]{daly2025}%
  \BibitemOpen
  \bibfield  {author} {\bibinfo {author} {\bibfnamefont {Declan~M.}\
  \bibnamefont {Daly}}, \bibinfo {author} {\bibfnamefont {Niko~R.}\
  \bibnamefont {Reed}}, \bibinfo {author} {\bibfnamefont {Stephen~J.}\
  \bibnamefont {DeVience}}, \bibinfo {author} {\bibfnamefont {Zechuan}\
  \bibnamefont {Yin}}, \bibinfo {author} {\bibfnamefont {Johannes}\
  \bibnamefont {Cremer}}, \bibinfo {author} {\bibfnamefont {Andrew~J.}\
  \bibnamefont {Beling}}, \bibinfo {author} {\bibfnamefont {John~W.}\
  \bibnamefont {Blanchard}}, \ and\ \bibinfo {author} {\bibfnamefont
  {Ronald~L.}\ \bibnamefont {Walsworth}},\ }\bibfield  {title} {\enquote
  {\bibinfo {title} {Prospects for ultralow-mass nuclear magnetic resonance
  using spin defects in hexagonal boron nitride},}\ }\href
  {https://arxiv.org/abs/2505.00383} {\bibfield  {journal} {\bibinfo  {journal}
  {arXiv:2505.00383}\ } (\bibinfo {year} {2025})}\BibitemShut {NoStop}%
\bibitem [{\citenamefont {Durand}\ \emph {et~al.}(2023)\citenamefont {Durand},
  \citenamefont {Clua-Provost}, \citenamefont {Fabre}, \citenamefont {Kumar},
  \citenamefont {Li}, \citenamefont {Edgar}, \citenamefont {Udvarhelyi},
  \citenamefont {Gali}, \citenamefont {Marie}, \citenamefont {Robert},
  \citenamefont {G\'erard}, \citenamefont {Gil}, \citenamefont {Cassabois},\
  and\ \citenamefont {Jacques}}]{DurandPRL2023}%
  \BibitemOpen
  \bibfield  {author} {\bibinfo {author} {\bibfnamefont {A.}~\bibnamefont
  {Durand}}, \bibinfo {author} {\bibfnamefont {T.}~\bibnamefont
  {Clua-Provost}}, \bibinfo {author} {\bibfnamefont {F.}~\bibnamefont {Fabre}},
  \bibinfo {author} {\bibfnamefont {P.}~\bibnamefont {Kumar}}, \bibinfo
  {author} {\bibfnamefont {J.}~\bibnamefont {Li}}, \bibinfo {author}
  {\bibfnamefont {J.~H.}\ \bibnamefont {Edgar}}, \bibinfo {author}
  {\bibfnamefont {P.}~\bibnamefont {Udvarhelyi}}, \bibinfo {author}
  {\bibfnamefont {A.}~\bibnamefont {Gali}}, \bibinfo {author} {\bibfnamefont
  {X.}~\bibnamefont {Marie}}, \bibinfo {author} {\bibfnamefont
  {C.}~\bibnamefont {Robert}}, \bibinfo {author} {\bibfnamefont {J.~M.}\
  \bibnamefont {G\'erard}}, \bibinfo {author} {\bibfnamefont {B.}~\bibnamefont
  {Gil}}, \bibinfo {author} {\bibfnamefont {G.}~\bibnamefont {Cassabois}}, \
  and\ \bibinfo {author} {\bibfnamefont {V.}~\bibnamefont {Jacques}},\
  }\bibfield  {title} {\enquote {\bibinfo {title} {Optically active spin
  defects in few-layer thick hexagonal boron nitride},}\ }\href
  {https://link.aps.org/doi/10.1103/PhysRevLett.131.116902} {\bibfield
  {journal} {\bibinfo  {journal} {Phys. Rev. Lett.}\ }\textbf {\bibinfo
  {volume} {131}},\ \bibinfo {pages} {116902} (\bibinfo {year}
  {2023})}\BibitemShut {NoStop}%
\bibitem [{\citenamefont {Zhou}\ \emph
  {et~al.}(2024{\natexlab{b}})\citenamefont {Zhou}, \citenamefont {Lu},
  \citenamefont {Chen}, \citenamefont {Huang}, \citenamefont {Yan},
  \citenamefont {Al-matouq}, \citenamefont {Chang}, \citenamefont {Djugba},
  \citenamefont {Jiang}, \citenamefont {Wang},\ and\ \citenamefont
  {Du}}]{Zhou2024}%
  \BibitemOpen
  \bibfield  {author} {\bibinfo {author} {\bibfnamefont {Jingcheng}\
  \bibnamefont {Zhou}}, \bibinfo {author} {\bibfnamefont {Hanyi}\ \bibnamefont
  {Lu}}, \bibinfo {author} {\bibfnamefont {Di}~\bibnamefont {Chen}}, \bibinfo
  {author} {\bibfnamefont {Mengqi}\ \bibnamefont {Huang}}, \bibinfo {author}
  {\bibfnamefont {Gerald~Q.}\ \bibnamefont {Yan}}, \bibinfo {author}
  {\bibfnamefont {Faris}\ \bibnamefont {Al-matouq}}, \bibinfo {author}
  {\bibfnamefont {Jiu}\ \bibnamefont {Chang}}, \bibinfo {author} {\bibfnamefont
  {Dziga}\ \bibnamefont {Djugba}}, \bibinfo {author} {\bibfnamefont {Zhigang}\
  \bibnamefont {Jiang}}, \bibinfo {author} {\bibfnamefont {Hailong}\
  \bibnamefont {Wang}}, \ and\ \bibinfo {author} {\bibfnamefont {Chunhui~Rita}\
  \bibnamefont {Du}},\ }\bibfield  {title} {\enquote {\bibinfo {title} {Sensing
  spin wave excitations by spin defects in few-layer-thick hexagonal boron
  nitride},}\ }\href {https://www.science.org/doi/abs/10.1126/sciadv.adk8495}
  {\bibfield  {journal} {\bibinfo  {journal} {Science Advances}\ }\textbf
  {\bibinfo {volume} {10}},\ \bibinfo {pages} {eadk8495} (\bibinfo {year}
  {2024}{\natexlab{b}})}\BibitemShut {NoStop}%
\bibitem [{\citenamefont {Clua-Provost}\ \emph {et~al.}(2024)\citenamefont
  {Clua-Provost}, \citenamefont {Durand}, \citenamefont {Frauni{\'e}},
  \citenamefont {Robert}, \citenamefont {Marie}, \citenamefont {Li},
  \citenamefont {Edgar}, \citenamefont {Gil}, \citenamefont {G{\'e}rard},
  \citenamefont {Cassabois},\ and\ \citenamefont {Jacques}}]{CluaNanoLett2024}%
  \BibitemOpen
  \bibfield  {author} {\bibinfo {author} {\bibfnamefont {Tristan}\ \bibnamefont
  {Clua-Provost}}, \bibinfo {author} {\bibfnamefont {Alrik}\ \bibnamefont
  {Durand}}, \bibinfo {author} {\bibfnamefont {Jules}\ \bibnamefont
  {Frauni{\'e}}}, \bibinfo {author} {\bibfnamefont {C{\'e}dric}\ \bibnamefont
  {Robert}}, \bibinfo {author} {\bibfnamefont {Xavier}\ \bibnamefont {Marie}},
  \bibinfo {author} {\bibfnamefont {Jiahan}\ \bibnamefont {Li}}, \bibinfo
  {author} {\bibfnamefont {James~H.}\ \bibnamefont {Edgar}}, \bibinfo {author}
  {\bibfnamefont {Bernard}\ \bibnamefont {Gil}}, \bibinfo {author}
  {\bibfnamefont {Jean-Michel}\ \bibnamefont {G{\'e}rard}}, \bibinfo {author}
  {\bibfnamefont {Guillaume}\ \bibnamefont {Cassabois}}, \ and\ \bibinfo
  {author} {\bibfnamefont {Vincent}\ \bibnamefont {Jacques}},\ }\bibfield
  {title} {\enquote {\bibinfo {title} {Impact of thickness-dependent
  nanophotonic effects on the optical response of color centers in hexagonal
  boron nitride},}\ }\href {https://doi.org/10.1021/acs.nanolett.4c03300}
  {\bibfield  {journal} {\bibinfo  {journal} {Nano Letters}\ }\textbf {\bibinfo
  {volume} {24}},\ \bibinfo {pages} {12915--12920} (\bibinfo {year}
  {2024})}\BibitemShut {NoStop}%
\bibitem [{\citenamefont {Frauni{\'e}}\ \emph {et~al.}(2026)\citenamefont
  {Frauni{\'e}}, \citenamefont {Glazov}, \citenamefont {Roux}, \citenamefont
  {Torres-Dias}, \citenamefont {Crunteanu-Stanescu}, \citenamefont {Fournier},
  \citenamefont {Dehaghani}, \citenamefont {Clua-Provost}, \citenamefont
  {Lagarde}, \citenamefont {Lombez}, \citenamefont {Marie}, \citenamefont
  {Blon}, \citenamefont {Lassagne}, \citenamefont {Poirier}, \citenamefont
  {Edgar}, \citenamefont {Jacques},\ and\ \citenamefont {Robert}}]{Jules2026}%
  \BibitemOpen
  \bibfield  {author} {\bibinfo {author} {\bibfnamefont {Jules}\ \bibnamefont
  {Frauni{\'e}}}, \bibinfo {author} {\bibfnamefont {Mikhail~M.}\ \bibnamefont
  {Glazov}}, \bibinfo {author} {\bibfnamefont {S{\'e}bastien}\ \bibnamefont
  {Roux}}, \bibinfo {author} {\bibfnamefont {Abraao~Cefas}\ \bibnamefont
  {Torres-Dias}}, \bibinfo {author} {\bibfnamefont {Cora}\ \bibnamefont
  {Crunteanu-Stanescu}}, \bibinfo {author} {\bibfnamefont {Tom}\ \bibnamefont
  {Fournier}}, \bibinfo {author} {\bibfnamefont {Maryam~S.}\ \bibnamefont
  {Dehaghani}}, \bibinfo {author} {\bibfnamefont {Tristan}\ \bibnamefont
  {Clua-Provost}}, \bibinfo {author} {\bibfnamefont {Delphine}\ \bibnamefont
  {Lagarde}}, \bibinfo {author} {\bibfnamefont {Laurent}\ \bibnamefont
  {Lombez}}, \bibinfo {author} {\bibfnamefont {Xavier}\ \bibnamefont {Marie}},
  \bibinfo {author} {\bibfnamefont {Thomas}\ \bibnamefont {Blon}}, \bibinfo
  {author} {\bibfnamefont {Benjamin}\ \bibnamefont {Lassagne}}, \bibinfo
  {author} {\bibfnamefont {Thomas}\ \bibnamefont {Poirier}}, \bibinfo {author}
  {\bibfnamefont {James~H.}\ \bibnamefont {Edgar}}, \bibinfo {author}
  {\bibfnamefont {Vincent}\ \bibnamefont {Jacques}}, \ and\ \bibinfo {author}
  {\bibfnamefont {Cedric}\ \bibnamefont {Robert}},\ }\bibfield  {title}
  {\enquote {\bibinfo {title} {Nonradiative energy transfer between boron
  vacancies in hexagonal boron nitride and other two-dimensional materials},}\
  }\href {https://link.aps.org/doi/10.1103/8nrk-cs5x} {\bibfield  {journal}
  {\bibinfo  {journal} {Phys. Rev. B}\ }\textbf {\bibinfo {volume} {114}},\
  \bibinfo {pages} {L171403} (\bibinfo {year} {2026})}\BibitemShut {NoStop}%
\bibitem [{\citenamefont {Rondin}\ \emph {et~al.}(2010)\citenamefont {Rondin},
  \citenamefont {Dantelle}, \citenamefont {Slablab}, \citenamefont {Grosshans},
  \citenamefont {Treussart}, \citenamefont {Bergonzo}, \citenamefont
  {Perruchas}, \citenamefont {Gacoin}, \citenamefont {Chaigneau}, \citenamefont
  {Chang}, \citenamefont {Jacques},\ and\ \citenamefont
  {Roch}}]{PhysRevB.82.115449}%
  \BibitemOpen
  \bibfield  {author} {\bibinfo {author} {\bibfnamefont {L.}~\bibnamefont
  {Rondin}}, \bibinfo {author} {\bibfnamefont {G.}~\bibnamefont {Dantelle}},
  \bibinfo {author} {\bibfnamefont {A.}~\bibnamefont {Slablab}}, \bibinfo
  {author} {\bibfnamefont {F.}~\bibnamefont {Grosshans}}, \bibinfo {author}
  {\bibfnamefont {F.}~\bibnamefont {Treussart}}, \bibinfo {author}
  {\bibfnamefont {P.}~\bibnamefont {Bergonzo}}, \bibinfo {author}
  {\bibfnamefont {S.}~\bibnamefont {Perruchas}}, \bibinfo {author}
  {\bibfnamefont {T.}~\bibnamefont {Gacoin}}, \bibinfo {author} {\bibfnamefont
  {M.}~\bibnamefont {Chaigneau}}, \bibinfo {author} {\bibfnamefont {H.-C.}\
  \bibnamefont {Chang}}, \bibinfo {author} {\bibfnamefont {V.}~\bibnamefont
  {Jacques}}, \ and\ \bibinfo {author} {\bibfnamefont {J.-F.}\ \bibnamefont
  {Roch}},\ }\bibfield  {title} {\enquote {\bibinfo {title} {Surface-induced
  charge state conversion of nitrogen-vacancy defects in nanodiamonds},}\
  }\href {\doibase 10.1103/PhysRevB.82.115449} {\bibfield  {journal} {\bibinfo
  {journal} {Phys. Rev. B}\ }\textbf {\bibinfo {volume} {82}},\ \bibinfo
  {pages} {115449} (\bibinfo {year} {2010})}\BibitemShut {NoStop}%
\bibitem [{\citenamefont {Hauf}\ \emph {et~al.}(2011)\citenamefont {Hauf},
  \citenamefont {Grotz}, \citenamefont {Naydenov}, \citenamefont {Dankerl},
  \citenamefont {Pezzagna}, \citenamefont {Meijer}, \citenamefont {Jelezko},
  \citenamefont {Wrachtrup}, \citenamefont {Stutzmann}, \citenamefont
  {Reinhard},\ and\ \citenamefont {Garrido}}]{PhysRevB.83.081304}%
  \BibitemOpen
  \bibfield  {author} {\bibinfo {author} {\bibfnamefont {M.~V.}\ \bibnamefont
  {Hauf}}, \bibinfo {author} {\bibfnamefont {B.}~\bibnamefont {Grotz}},
  \bibinfo {author} {\bibfnamefont {B.}~\bibnamefont {Naydenov}}, \bibinfo
  {author} {\bibfnamefont {M.}~\bibnamefont {Dankerl}}, \bibinfo {author}
  {\bibfnamefont {S.}~\bibnamefont {Pezzagna}}, \bibinfo {author}
  {\bibfnamefont {J.}~\bibnamefont {Meijer}}, \bibinfo {author} {\bibfnamefont
  {F.}~\bibnamefont {Jelezko}}, \bibinfo {author} {\bibfnamefont
  {J.}~\bibnamefont {Wrachtrup}}, \bibinfo {author} {\bibfnamefont
  {M.}~\bibnamefont {Stutzmann}}, \bibinfo {author} {\bibfnamefont
  {F.}~\bibnamefont {Reinhard}}, \ and\ \bibinfo {author} {\bibfnamefont
  {J.~A.}\ \bibnamefont {Garrido}},\ }\bibfield  {title} {\enquote {\bibinfo
  {title} {Chemical control of the charge state of nitrogen-vacancy centers in
  diamond},}\ }\href {\doibase 10.1103/PhysRevB.83.081304} {\bibfield
  {journal} {\bibinfo  {journal} {Phys. Rev. B}\ }\textbf {\bibinfo {volume}
  {83}},\ \bibinfo {pages} {081304} (\bibinfo {year} {2011})}\BibitemShut
  {NoStop}%
\bibitem [{\citenamefont {Bluvstein}\ \emph {et~al.}(2019)\citenamefont
  {Bluvstein}, \citenamefont {Zhang},\ and\ \citenamefont
  {Jayich}}]{PhysRevLett.122.076101}%
  \BibitemOpen
  \bibfield  {author} {\bibinfo {author} {\bibfnamefont {Dolev}\ \bibnamefont
  {Bluvstein}}, \bibinfo {author} {\bibfnamefont {Zhiran}\ \bibnamefont
  {Zhang}}, \ and\ \bibinfo {author} {\bibfnamefont {Ania C.~Bleszynski}\
  \bibnamefont {Jayich}},\ }\bibfield  {title} {\enquote {\bibinfo {title}
  {Identifying and mitigating charge instabilities in shallow diamond
  nitrogen-vacancy centers},}\ }\href {\doibase 10.1103/PhysRevLett.122.076101}
  {\bibfield  {journal} {\bibinfo  {journal} {Phys. Rev. Lett.}\ }\textbf
  {\bibinfo {volume} {122}},\ \bibinfo {pages} {076101} (\bibinfo {year}
  {2019})}\BibitemShut {NoStop}%
\bibitem [{\citenamefont {Haykal}\ \emph {et~al.}(2022)\citenamefont {Haykal},
  \citenamefont {Tanos}, \citenamefont {Minotto}, \citenamefont {Durand},
  \citenamefont {Fabre}, \citenamefont {Li}, \citenamefont {Edgar},
  \citenamefont {Iv{\'a}dy}, \citenamefont {Gali}, \citenamefont {Michel},
  \citenamefont {Dr{\'e}au}, \citenamefont {Gil}, \citenamefont {Cassabois},\
  and\ \citenamefont {Jacques}}]{haykal2021decoherence}%
  \BibitemOpen
  \bibfield  {author} {\bibinfo {author} {\bibfnamefont {A.}~\bibnamefont
  {Haykal}}, \bibinfo {author} {\bibfnamefont {R.}~\bibnamefont {Tanos}},
  \bibinfo {author} {\bibfnamefont {N.}~\bibnamefont {Minotto}}, \bibinfo
  {author} {\bibfnamefont {A.}~\bibnamefont {Durand}}, \bibinfo {author}
  {\bibfnamefont {F.}~\bibnamefont {Fabre}}, \bibinfo {author} {\bibfnamefont
  {J.}~\bibnamefont {Li}}, \bibinfo {author} {\bibfnamefont {J.~H.}\
  \bibnamefont {Edgar}}, \bibinfo {author} {\bibfnamefont {V.}~\bibnamefont
  {Iv{\'a}dy}}, \bibinfo {author} {\bibfnamefont {A.}~\bibnamefont {Gali}},
  \bibinfo {author} {\bibfnamefont {T.}~\bibnamefont {Michel}}, \bibinfo
  {author} {\bibfnamefont {A.}~\bibnamefont {Dr{\'e}au}}, \bibinfo {author}
  {\bibfnamefont {B.}~\bibnamefont {Gil}}, \bibinfo {author} {\bibfnamefont
  {G.}~\bibnamefont {Cassabois}}, \ and\ \bibinfo {author} {\bibfnamefont
  {V.}~\bibnamefont {Jacques}},\ }\bibfield  {title} {\enquote {\bibinfo
  {title} {Decoherence of V$_{\rm B}^{-}$ spin defects in monoisotopic
  hexagonal boron nitride},}\ }\href
  {https://doi.org/10.1038/s41467-022-31743-0} {\bibfield  {journal} {\bibinfo
  {journal} {Nature Communications}\ }\textbf {\bibinfo {volume} {13}},\
  \bibinfo {pages} {4347} (\bibinfo {year} {2022})}\BibitemShut {NoStop}%
\bibitem [{\citenamefont {Gong}\ \emph {et~al.}(2023)\citenamefont {Gong},
  \citenamefont {He}, \citenamefont {Gao}, \citenamefont {Ju}, \citenamefont
  {Liu}, \citenamefont {Ye}, \citenamefont {Henriksen}, \citenamefont {Li},\
  and\ \citenamefont {Zu}}]{Gong2023NatCom}%
  \BibitemOpen
  \bibfield  {author} {\bibinfo {author} {\bibfnamefont {Ruotian}\ \bibnamefont
  {Gong}}, \bibinfo {author} {\bibfnamefont {Guanghui}\ \bibnamefont {He}},
  \bibinfo {author} {\bibfnamefont {Xingyu}\ \bibnamefont {Gao}}, \bibinfo
  {author} {\bibfnamefont {Peng}\ \bibnamefont {Ju}}, \bibinfo {author}
  {\bibfnamefont {Zhongyuan}\ \bibnamefont {Liu}}, \bibinfo {author}
  {\bibfnamefont {Bingtian}\ \bibnamefont {Ye}}, \bibinfo {author}
  {\bibfnamefont {Erik~A.}\ \bibnamefont {Henriksen}}, \bibinfo {author}
  {\bibfnamefont {Tongcang}\ \bibnamefont {Li}}, \ and\ \bibinfo {author}
  {\bibfnamefont {Chong}\ \bibnamefont {Zu}},\ }\bibfield  {title} {\enquote
  {\bibinfo {title} {Coherent dynamics of strongly interacting electronic spin
  defects in hexagonal boron nitride},}\ }\href
  {https://doi.org/10.1038/s41467-023-39115-y} {\bibfield  {journal} {\bibinfo
  {journal} {Nature Communications}\ }\textbf {\bibinfo {volume} {14}},\
  \bibinfo {pages} {3299} (\bibinfo {year} {2023})}\BibitemShut {NoStop}%
\bibitem [{\citenamefont {Rizzato}\ \emph {et~al.}(2023)\citenamefont
  {Rizzato}, \citenamefont {Schalk}, \citenamefont {Mohr}, \citenamefont
  {Hermann}, \citenamefont {Leibold}, \citenamefont {Bruckmaier}, \citenamefont
  {Salvitti}, \citenamefont {Qian}, \citenamefont {Ji}, \citenamefont
  {Astakhov}, \citenamefont {Kentsch}, \citenamefont {Helm}, \citenamefont
  {Stier}, \citenamefont {Finley},\ and\ \citenamefont {Bucher}}]{Rizzato2023}%
  \BibitemOpen
  \bibfield  {author} {\bibinfo {author} {\bibfnamefont {Roberto}\ \bibnamefont
  {Rizzato}}, \bibinfo {author} {\bibfnamefont {Martin}\ \bibnamefont
  {Schalk}}, \bibinfo {author} {\bibfnamefont {Stephan}\ \bibnamefont {Mohr}},
  \bibinfo {author} {\bibfnamefont {Jens~C.}\ \bibnamefont {Hermann}}, \bibinfo
  {author} {\bibfnamefont {Joachim~P.}\ \bibnamefont {Leibold}}, \bibinfo
  {author} {\bibfnamefont {Fleming}\ \bibnamefont {Bruckmaier}}, \bibinfo
  {author} {\bibfnamefont {Giovanna}\ \bibnamefont {Salvitti}}, \bibinfo
  {author} {\bibfnamefont {Chenjiang}\ \bibnamefont {Qian}}, \bibinfo {author}
  {\bibfnamefont {Peirui}\ \bibnamefont {Ji}}, \bibinfo {author} {\bibfnamefont
  {Georgy~V.}\ \bibnamefont {Astakhov}}, \bibinfo {author} {\bibfnamefont
  {Ulrich}\ \bibnamefont {Kentsch}}, \bibinfo {author} {\bibfnamefont
  {Manfred}\ \bibnamefont {Helm}}, \bibinfo {author} {\bibfnamefont
  {Andreas~V.}\ \bibnamefont {Stier}}, \bibinfo {author} {\bibfnamefont
  {Jonathan~J.}\ \bibnamefont {Finley}}, \ and\ \bibinfo {author}
  {\bibfnamefont {Dominik~B.}\ \bibnamefont {Bucher}},\ }\bibfield  {title}
  {\enquote {\bibinfo {title} {Extending the coherence of spin defects in hBN
  enables advanced qubit control and quantum sensing},}\ }\href
  {https://doi.org/10.1038/s41467-023-40473-w} {\bibfield  {journal} {\bibinfo
  {journal} {Nature Communications}\ }\textbf {\bibinfo {volume} {14}},\
  \bibinfo {pages} {5089} (\bibinfo {year} {2023})}\BibitemShut {NoStop}%
\bibitem [{\citenamefont {Tárkányi}\ and\ \citenamefont
  {Ivády}(2026)}]{Tarkanyi2026}%
  \BibitemOpen
  \bibfield  {author} {\bibinfo {author} {\bibfnamefont {András}\ \bibnamefont
  {Tárkányi}}\ and\ \bibinfo {author} {\bibfnamefont {Viktor}\ \bibnamefont
  {Ivády}},\ }\bibfield  {title} {\enquote {\bibinfo {title} {Understanding
  decoherence of the boron vacancy center in hexagonal boron nitride},}\ }\href
  {https://advanced.onlinelibrary.wiley.com/doi/abs/10.1002/adfm.202511300}
  {\bibfield  {journal} {\bibinfo  {journal} {Advanced Functional Materials}\
  }\textbf {\bibinfo {volume} {36}},\ \bibinfo {pages} {e11300} (\bibinfo
  {year} {2026})}\BibitemShut {NoStop}%
\bibitem [{\citenamefont {Lee}\ \emph {et~al.}(2026)\citenamefont {Lee},
  \citenamefont {Kim}, \citenamefont {Park},\ and\ \citenamefont
  {Seo}}]{Lee2026}%
  \BibitemOpen
  \bibfield  {author} {\bibinfo {author} {\bibfnamefont {Jaewook}\ \bibnamefont
  {Lee}}, \bibinfo {author} {\bibfnamefont {Hyeonsu}\ \bibnamefont {Kim}},
  \bibinfo {author} {\bibfnamefont {Huijin}\ \bibnamefont {Park}}, \ and\
  \bibinfo {author} {\bibfnamefont {Hosung}\ \bibnamefont {Seo}},\ }\bibfield
  {title} {\enquote {\bibinfo {title} {Magnetic-field dependent V$_{\rm B}^-$
  spin decoherence in hexagonal boron nitrides: A first-principles study},}\
  }\href
  {https://advanced.onlinelibrary.wiley.com/doi/abs/10.1002/adfm.202511274}
  {\bibfield  {journal} {\bibinfo  {journal} {Advanced Functional Materials}\
  }\textbf {\bibinfo {volume} {36}},\ \bibinfo {pages} {e11274} (\bibinfo
  {year} {2026})}\BibitemShut {NoStop}%
\bibitem [{\citenamefont {Gong}\ \emph {et~al.}(2024)\citenamefont {Gong},
  \citenamefont {Du}, \citenamefont {Janzen}, \citenamefont {Liu},
  \citenamefont {Liu}, \citenamefont {He}, \citenamefont {Ye}, \citenamefont
  {Li}, \citenamefont {Yao}, \citenamefont {Edgar}, \citenamefont {Henriksen},\
  and\ \citenamefont {Zu}}]{Gong2024}%
  \BibitemOpen
  \bibfield  {author} {\bibinfo {author} {\bibfnamefont {Ruotian}\ \bibnamefont
  {Gong}}, \bibinfo {author} {\bibfnamefont {Xinyi}\ \bibnamefont {Du}},
  \bibinfo {author} {\bibfnamefont {Eli}\ \bibnamefont {Janzen}}, \bibinfo
  {author} {\bibfnamefont {Vincent}\ \bibnamefont {Liu}}, \bibinfo {author}
  {\bibfnamefont {Zhongyuan}\ \bibnamefont {Liu}}, \bibinfo {author}
  {\bibfnamefont {Guanghui}\ \bibnamefont {He}}, \bibinfo {author}
  {\bibfnamefont {Bingtian}\ \bibnamefont {Ye}}, \bibinfo {author}
  {\bibfnamefont {Tongcang}\ \bibnamefont {Li}}, \bibinfo {author}
  {\bibfnamefont {Norman~Y.}\ \bibnamefont {Yao}}, \bibinfo {author}
  {\bibfnamefont {James~H.}\ \bibnamefont {Edgar}}, \bibinfo {author}
  {\bibfnamefont {Erik~A.}\ \bibnamefont {Henriksen}}, \ and\ \bibinfo {author}
  {\bibfnamefont {Chong}\ \bibnamefont {Zu}},\ }\bibfield  {title} {\enquote
  {\bibinfo {title} {Isotope engineering for spin defects in van der Waals
  materials},}\ }\href {https://doi.org/10.1038/s41467-023-44494-3} {\bibfield
  {journal} {\bibinfo  {journal} {Nature Communications}\ }\textbf {\bibinfo
  {volume} {15}},\ \bibinfo {pages} {104} (\bibinfo {year} {2024})}\BibitemShut
  {NoStop}%
\bibitem [{\citenamefont {Clua-Provost}\ \emph {et~al.}(2023)\citenamefont
  {Clua-Provost}, \citenamefont {Durand}, \citenamefont {Mu}, \citenamefont
  {Rastoin}, \citenamefont {Frauni\'e}, \citenamefont {Janzen}, \citenamefont
  {Schutte}, \citenamefont {Edgar}, \citenamefont {Seine}, \citenamefont
  {Claverie}, \citenamefont {Marie}, \citenamefont {Robert}, \citenamefont
  {Gil}, \citenamefont {Cassabois},\ and\ \citenamefont {Jacques}}]{Clua2023}%
  \BibitemOpen
  \bibfield  {author} {\bibinfo {author} {\bibfnamefont {T.}~\bibnamefont
  {Clua-Provost}}, \bibinfo {author} {\bibfnamefont {A.}~\bibnamefont
  {Durand}}, \bibinfo {author} {\bibfnamefont {Z.}~\bibnamefont {Mu}}, \bibinfo
  {author} {\bibfnamefont {T.}~\bibnamefont {Rastoin}}, \bibinfo {author}
  {\bibfnamefont {J.}~\bibnamefont {Frauni\'e}}, \bibinfo {author}
  {\bibfnamefont {E.}~\bibnamefont {Janzen}}, \bibinfo {author} {\bibfnamefont
  {H.}~\bibnamefont {Schutte}}, \bibinfo {author} {\bibfnamefont {J.~H.}\
  \bibnamefont {Edgar}}, \bibinfo {author} {\bibfnamefont {G.}~\bibnamefont
  {Seine}}, \bibinfo {author} {\bibfnamefont {A.}~\bibnamefont {Claverie}},
  \bibinfo {author} {\bibfnamefont {X.}~\bibnamefont {Marie}}, \bibinfo
  {author} {\bibfnamefont {C.}~\bibnamefont {Robert}}, \bibinfo {author}
  {\bibfnamefont {B.}~\bibnamefont {Gil}}, \bibinfo {author} {\bibfnamefont
  {G.}~\bibnamefont {Cassabois}}, \ and\ \bibinfo {author} {\bibfnamefont
  {V.}~\bibnamefont {Jacques}},\ }\bibfield  {title} {\enquote {\bibinfo
  {title} {Isotopic control of the boron-vacancy spin defect in hexagonal boron
  nitride},}\ }\href {https://link.aps.org/doi/10.1103/PhysRevLett.131.126901}
  {\bibfield  {journal} {\bibinfo  {journal} {Phys. Rev. Lett.}\ }\textbf
  {\bibinfo {volume} {131}},\ \bibinfo {pages} {126901} (\bibinfo {year}
  {2023})}\BibitemShut {NoStop}%
\bibitem [{\citenamefont {Myers}\ \emph {et~al.}(2014)\citenamefont {Myers},
  \citenamefont {Das}, \citenamefont {Dartiailh}, \citenamefont {Ohno},
  \citenamefont {Awschalom},\ and\ \citenamefont
  {Bleszynski~Jayich}}]{myers_probing_2014}%
  \BibitemOpen
  \bibfield  {author} {\bibinfo {author} {\bibfnamefont {B.~A.}\ \bibnamefont
  {Myers}}, \bibinfo {author} {\bibfnamefont {A.}~\bibnamefont {Das}}, \bibinfo
  {author} {\bibfnamefont {M.~C.}\ \bibnamefont {Dartiailh}}, \bibinfo {author}
  {\bibfnamefont {K.}~\bibnamefont {Ohno}}, \bibinfo {author} {\bibfnamefont
  {D.~D.}\ \bibnamefont {Awschalom}}, \ and\ \bibinfo {author} {\bibfnamefont
  {A.~C.}\ \bibnamefont {Bleszynski~Jayich}},\ }\bibfield  {title} {\enquote
  {\bibinfo {title} {Probing surface noise with depth-calibrated spins in
  diamond},}\ }\href {https://link.aps.org/doi/10.1103/PhysRevLett.113.027602}
  {\bibfield  {journal} {\bibinfo  {journal} {Phys. Rev. Lett.}\ }\textbf
  {\bibinfo {volume} {113}},\ \bibinfo {pages} {027602} (\bibinfo {year}
  {2014})}\BibitemShut {NoStop}%
\bibitem [{\citenamefont {Rosskopf}\ \emph {et~al.}(2014)\citenamefont
  {Rosskopf}, \citenamefont {Dussaux}, \citenamefont {Ohashi}, \citenamefont
  {Loretz}, \citenamefont {Schirhagl}, \citenamefont {Watanabe}, \citenamefont
  {Shikata}, \citenamefont {Itoh},\ and\ \citenamefont
  {Degen}}]{rosskopf_investigation_2014}%
  \BibitemOpen
  \bibfield  {author} {\bibinfo {author} {\bibfnamefont {T.}~\bibnamefont
  {Rosskopf}}, \bibinfo {author} {\bibfnamefont {A.}~\bibnamefont {Dussaux}},
  \bibinfo {author} {\bibfnamefont {K.}~\bibnamefont {Ohashi}}, \bibinfo
  {author} {\bibfnamefont {M.}~\bibnamefont {Loretz}}, \bibinfo {author}
  {\bibfnamefont {R.}~\bibnamefont {Schirhagl}}, \bibinfo {author}
  {\bibfnamefont {H.}~\bibnamefont {Watanabe}}, \bibinfo {author}
  {\bibfnamefont {S.}~\bibnamefont {Shikata}}, \bibinfo {author} {\bibfnamefont
  {K.~M.}\ \bibnamefont {Itoh}}, \ and\ \bibinfo {author} {\bibfnamefont
  {C.~L.}\ \bibnamefont {Degen}},\ }\bibfield  {title} {\enquote {\bibinfo
  {title} {Investigation of surface magnetic noise by shallow spins in
  diamond},}\ }\href {https://link.aps.org/doi/10.1103/PhysRevLett.112.147602}
  {\bibfield  {journal} {\bibinfo  {journal} {Phys. Rev. Lett.}\ }\textbf
  {\bibinfo {volume} {112}},\ \bibinfo {pages} {147602} (\bibinfo {year}
  {2014})}\BibitemShut {NoStop}%
\bibitem [{\citenamefont {Romach}\ \emph {et~al.}(2015)\citenamefont {Romach},
  \citenamefont {M{\"u}ller}, \citenamefont {Unden}, \citenamefont {Rogers},
  \citenamefont {Isoda}, \citenamefont {Itoh}, \citenamefont {Markham},
  \citenamefont {Stacey}, \citenamefont {Meijer}, \citenamefont {Pezzagna},
  \citenamefont {Naydenov}, \citenamefont {McGuinness}, \citenamefont
  {Bar-Gill},\ and\ \citenamefont {Jelezko}}]{romach_spectroscopy_2015}%
  \BibitemOpen
  \bibfield  {author} {\bibinfo {author} {\bibfnamefont {Y.}~\bibnamefont
  {Romach}}, \bibinfo {author} {\bibfnamefont {C.}~\bibnamefont {M{\"u}ller}},
  \bibinfo {author} {\bibfnamefont {T.}~\bibnamefont {Unden}}, \bibinfo
  {author} {\bibfnamefont {L.~J.}\ \bibnamefont {Rogers}}, \bibinfo {author}
  {\bibfnamefont {T.}~\bibnamefont {Isoda}}, \bibinfo {author} {\bibfnamefont
  {K.~M.}\ \bibnamefont {Itoh}}, \bibinfo {author} {\bibfnamefont
  {M.}~\bibnamefont {Markham}}, \bibinfo {author} {\bibfnamefont
  {A.}~\bibnamefont {Stacey}}, \bibinfo {author} {\bibfnamefont
  {J.}~\bibnamefont {Meijer}}, \bibinfo {author} {\bibfnamefont
  {S.}~\bibnamefont {Pezzagna}}, \bibinfo {author} {\bibfnamefont
  {B.}~\bibnamefont {Naydenov}}, \bibinfo {author} {\bibfnamefont {L.~P.}\
  \bibnamefont {McGuinness}}, \bibinfo {author} {\bibfnamefont
  {N.}~\bibnamefont {Bar-Gill}}, \ and\ \bibinfo {author} {\bibfnamefont
  {F.}~\bibnamefont {Jelezko}},\ }\bibfield  {title} {\enquote {\bibinfo
  {title} {Spectroscopy of surface-induced noise using shallow spins in
  diamond},}\ }\href {https://link.aps.org/doi/10.1103/PhysRevLett.114.017601}
  {\bibfield  {journal} {\bibinfo  {journal} {Phys. Rev. Lett.}\ }\textbf
  {\bibinfo {volume} {114}},\ \bibinfo {pages} {017601} (\bibinfo {year}
  {2015})}\BibitemShut {NoStop}%
\bibitem [{\citenamefont {Li}\ \emph {et~al.}(2021)\citenamefont {Li},
  \citenamefont {Glaser}, \citenamefont {Elias}, \citenamefont {Ye},
  \citenamefont {Evans}, \citenamefont {Xue}, \citenamefont {Liu},
  \citenamefont {Cassabois}, \citenamefont {Gil}, \citenamefont {Valvin},
  \citenamefont {Pelini}, \citenamefont {Yeats}, \citenamefont {He},
  \citenamefont {Liu},\ and\ \citenamefont {Edgar}}]{Li2021}%
  \BibitemOpen
  \bibfield  {author} {\bibinfo {author} {\bibfnamefont {Jiahan}\ \bibnamefont
  {Li}}, \bibinfo {author} {\bibfnamefont {Evan~R.}\ \bibnamefont {Glaser}},
  \bibinfo {author} {\bibfnamefont {Christine}\ \bibnamefont {Elias}}, \bibinfo
  {author} {\bibfnamefont {Gaihua}\ \bibnamefont {Ye}}, \bibinfo {author}
  {\bibfnamefont {Dylan}\ \bibnamefont {Evans}}, \bibinfo {author}
  {\bibfnamefont {Lianjie}\ \bibnamefont {Xue}}, \bibinfo {author}
  {\bibfnamefont {Song}\ \bibnamefont {Liu}}, \bibinfo {author} {\bibfnamefont
  {Guillaume}\ \bibnamefont {Cassabois}}, \bibinfo {author} {\bibfnamefont
  {Bernard}\ \bibnamefont {Gil}}, \bibinfo {author} {\bibfnamefont {Pierre}\
  \bibnamefont {Valvin}}, \bibinfo {author} {\bibfnamefont {Thomas}\
  \bibnamefont {Pelini}}, \bibinfo {author} {\bibfnamefont {Andrew~L.}\
  \bibnamefont {Yeats}}, \bibinfo {author} {\bibfnamefont {Rui}\ \bibnamefont
  {He}}, \bibinfo {author} {\bibfnamefont {Bin}\ \bibnamefont {Liu}}, \ and\
  \bibinfo {author} {\bibfnamefont {James~H.}\ \bibnamefont {Edgar}},\
  }\bibfield  {title} {\enquote {\bibinfo {title} {Defect engineering of
  monoisotopic hexagonal boron nitride crystals via neutron transmutation
  doping},}\ }\href {\doibase 10.1021/acs.chemmater.1c02849} {\bibfield
  {journal} {\bibinfo  {journal} {Chem. Mater.}\ }\textbf {\bibinfo {volume}
  {33}},\ \bibinfo {pages} {9231--9239} (\bibinfo {year} {2021})}\BibitemShut
  {NoStop}%
\bibitem [{\citenamefont {Janzen}\ \emph {et~al.}(2024)\citenamefont {Janzen},
  \citenamefont {Schutte}, \citenamefont {Plo}, \citenamefont {Rousseau},
  \citenamefont {Michel}, \citenamefont {Desrat}, \citenamefont {Valvin},
  \citenamefont {Jacques}, \citenamefont {Cassabois}, \citenamefont {Gil},\
  and\ \citenamefont {Edgar}}]{EdgarAdvMat}%
  \BibitemOpen
  \bibfield  {author} {\bibinfo {author} {\bibfnamefont {Eli}\ \bibnamefont
  {Janzen}}, \bibinfo {author} {\bibfnamefont {Hannah}\ \bibnamefont
  {Schutte}}, \bibinfo {author} {\bibfnamefont {Juliette}\ \bibnamefont {Plo}},
  \bibinfo {author} {\bibfnamefont {Adrien}\ \bibnamefont {Rousseau}}, \bibinfo
  {author} {\bibfnamefont {Thierry}\ \bibnamefont {Michel}}, \bibinfo {author}
  {\bibfnamefont {Wilfried}\ \bibnamefont {Desrat}}, \bibinfo {author}
  {\bibfnamefont {Pierre}\ \bibnamefont {Valvin}}, \bibinfo {author}
  {\bibfnamefont {Vincent}\ \bibnamefont {Jacques}}, \bibinfo {author}
  {\bibfnamefont {Guillaume}\ \bibnamefont {Cassabois}}, \bibinfo {author}
  {\bibfnamefont {Bernard}\ \bibnamefont {Gil}}, \ and\ \bibinfo {author}
  {\bibfnamefont {James~H.}\ \bibnamefont {Edgar}},\ }\bibfield  {title}
  {\enquote {\bibinfo {title} {Boron and nitrogen isotope effects on hexagonal
  boron nitride properties},}\ }\href
  {https://onlinelibrary.wiley.com/doi/abs/10.1002/adma.202306033} {\bibfield
  {journal} {\bibinfo  {journal} {Advanced Materials}\ }\textbf {\bibinfo
  {volume} {36}},\ \bibinfo {pages} {2306033} (\bibinfo {year}
  {2024})}\BibitemShut {NoStop}%
\bibitem [{\citenamefont {Lacaze}\ \emph {et~al.}(2026)\citenamefont {Lacaze},
  \citenamefont {Clua-Provost}, \citenamefont {Poirier}, \citenamefont
  {Houzelle}, \citenamefont {Crunteanu-Stanescu}, \citenamefont {Robert},
  \citenamefont {Michel}, \citenamefont {Gil}, \citenamefont {Cassabois},
  \citenamefont {Edgar},\ and\ \citenamefont {Jacques}}]{Lacaze2026}%
  \BibitemOpen
  \bibfield  {author} {\bibinfo {author} {\bibfnamefont {J.}~\bibnamefont
  {Lacaze}}, \bibinfo {author} {\bibfnamefont {T.}~\bibnamefont
  {Clua-Provost}}, \bibinfo {author} {\bibfnamefont {T.}~\bibnamefont
  {Poirier}}, \bibinfo {author} {\bibfnamefont {L.}~\bibnamefont {Houzelle}},
  \bibinfo {author} {\bibfnamefont {C.}~\bibnamefont {Crunteanu-Stanescu}},
  \bibinfo {author} {\bibfnamefont {C.}~\bibnamefont {Robert}}, \bibinfo
  {author} {\bibfnamefont {T.}~\bibnamefont {Michel}}, \bibinfo {author}
  {\bibfnamefont {B.}~\bibnamefont {Gil}}, \bibinfo {author} {\bibfnamefont
  {G.}~\bibnamefont {Cassabois}}, \bibinfo {author} {\bibfnamefont {J.~H.}\
  \bibnamefont {Edgar}}, \ and\ \bibinfo {author} {\bibfnamefont
  {V.}~\bibnamefont {Jacques}},\ }\bibfield  {title} {\enquote {\bibinfo
  {title} {Optimizing the performances of quantum sensing foils based on boron
  vacancy centers in hexagonal boron nitride},}\ }\href
  {https://arxiv.org/abs/2611.41751} {\bibfield  {journal} {\bibinfo  {journal}
  {arXiv:2611.41751}\ } (\bibinfo {year} {2026})}\BibitemShut {NoStop}%
\bibitem [{\citenamefont {Gorbachev}\ \emph {et~al.}(2011)\citenamefont
  {Gorbachev}, \citenamefont {Riaz}, \citenamefont {Nair}, \citenamefont
  {Jalil}, \citenamefont {Britnell}, \citenamefont {Belle}, \citenamefont
  {Hill}, \citenamefont {Novoselov}, \citenamefont {Watanabe}, \citenamefont
  {Taniguchi}, \citenamefont {Geim},\ and\ \citenamefont
  {Blake}}]{Gorbachev2011}%
  \BibitemOpen
  \bibfield  {author} {\bibinfo {author} {\bibfnamefont {Roman~V.}\
  \bibnamefont {Gorbachev}}, \bibinfo {author} {\bibfnamefont {Ibtsam}\
  \bibnamefont {Riaz}}, \bibinfo {author} {\bibfnamefont {Rahul~R.}\
  \bibnamefont {Nair}}, \bibinfo {author} {\bibfnamefont {Rashid}\ \bibnamefont
  {Jalil}}, \bibinfo {author} {\bibfnamefont {Liam}\ \bibnamefont {Britnell}},
  \bibinfo {author} {\bibfnamefont {Branson~D.}\ \bibnamefont {Belle}},
  \bibinfo {author} {\bibfnamefont {Ernie~W.}\ \bibnamefont {Hill}}, \bibinfo
  {author} {\bibfnamefont {Kostya~S.}\ \bibnamefont {Novoselov}}, \bibinfo
  {author} {\bibfnamefont {Kenji}\ \bibnamefont {Watanabe}}, \bibinfo {author}
  {\bibfnamefont {Takashi}\ \bibnamefont {Taniguchi}}, \bibinfo {author}
  {\bibfnamefont {Andre~K.}\ \bibnamefont {Geim}}, \ and\ \bibinfo {author}
  {\bibfnamefont {Peter}\ \bibnamefont {Blake}},\ }\bibfield  {title} {\enquote
  {\bibinfo {title} {Hunting for monolayer boron nitride: Optical and raman
  signatures},}\ }\href
  {https://onlinelibrary.wiley.com/doi/abs/10.1002/smll.201001628} {\bibfield
  {journal} {\bibinfo  {journal} {Small}\ }\textbf {\bibinfo {volume} {7}},\
  \bibinfo {pages} {465--468} (\bibinfo {year} {2011})}\BibitemShut {NoStop}%
\bibitem [{\citenamefont {Rousseau}\ \emph {et~al.}(2021)\citenamefont
  {Rousseau}, \citenamefont {Ren}, \citenamefont {Durand}, \citenamefont
  {Valvin}, \citenamefont {Gil}, \citenamefont {Watanabe}, \citenamefont
  {Taniguchi}, \citenamefont {Urbaszek}, \citenamefont {Marie}, \citenamefont
  {Robert},\ and\ \citenamefont {Cassabois}}]{Rousseau2021}%
  \BibitemOpen
  \bibfield  {author} {\bibinfo {author} {\bibfnamefont {Adrien}\ \bibnamefont
  {Rousseau}}, \bibinfo {author} {\bibfnamefont {Lei}\ \bibnamefont {Ren}},
  \bibinfo {author} {\bibfnamefont {Alrik}\ \bibnamefont {Durand}}, \bibinfo
  {author} {\bibfnamefont {Pierre}\ \bibnamefont {Valvin}}, \bibinfo {author}
  {\bibfnamefont {Bernard}\ \bibnamefont {Gil}}, \bibinfo {author}
  {\bibfnamefont {Kenji}\ \bibnamefont {Watanabe}}, \bibinfo {author}
  {\bibfnamefont {Takashi}\ \bibnamefont {Taniguchi}}, \bibinfo {author}
  {\bibfnamefont {Bernhard}\ \bibnamefont {Urbaszek}}, \bibinfo {author}
  {\bibfnamefont {Xavier}\ \bibnamefont {Marie}}, \bibinfo {author}
  {\bibfnamefont {C{\'e}dric}\ \bibnamefont {Robert}}, \ and\ \bibinfo {author}
  {\bibfnamefont {Guillaume}\ \bibnamefont {Cassabois}},\ }\bibfield  {title}
  {\enquote {\bibinfo {title} {Monolayer boron nitride: Hyperspectral imaging
  in the deep ultraviolet},}\ }\href {\doibase 10.1021/acs.nanolett.1c02531}
  {\bibfield  {journal} {\bibinfo  {journal} {Nano Letters}\ }\textbf {\bibinfo
  {volume} {21}},\ \bibinfo {pages} {10133--10138} (\bibinfo {year}
  {2021})}\BibitemShut {NoStop}%
\bibitem [{\citenamefont {Dean}\ \emph {et~al.}(2010)\citenamefont {Dean},
  \citenamefont {Young}, \citenamefont {Meric}, \citenamefont {Lee},
  \citenamefont {Wang}, \citenamefont {Sorgenfrei}, \citenamefont {Watanabe},
  \citenamefont {Taniguchi}, \citenamefont {Kim}, \citenamefont {Shepard},\
  and\ \citenamefont {Hone}}]{Dean2010}%
  \BibitemOpen
  \bibfield  {author} {\bibinfo {author} {\bibfnamefont {C.~R.}\ \bibnamefont
  {Dean}}, \bibinfo {author} {\bibfnamefont {A.~F.}\ \bibnamefont {Young}},
  \bibinfo {author} {\bibfnamefont {I.}~\bibnamefont {Meric}}, \bibinfo
  {author} {\bibfnamefont {C.}~\bibnamefont {Lee}}, \bibinfo {author}
  {\bibfnamefont {L.}~\bibnamefont {Wang}}, \bibinfo {author} {\bibfnamefont
  {S.}~\bibnamefont {Sorgenfrei}}, \bibinfo {author} {\bibfnamefont
  {K.}~\bibnamefont {Watanabe}}, \bibinfo {author} {\bibfnamefont
  {T.}~\bibnamefont {Taniguchi}}, \bibinfo {author} {\bibfnamefont
  {P.}~\bibnamefont {Kim}}, \bibinfo {author} {\bibfnamefont {K.~L.}\
  \bibnamefont {Shepard}}, \ and\ \bibinfo {author} {\bibfnamefont
  {J.}~\bibnamefont {Hone}},\ }\bibfield  {title} {\enquote {\bibinfo {title}
  {Boron nitride substrates for high-quality graphene electronics},}\ }\href
  {https://doi.org/10.1038/nnano.2010.172} {\bibfield  {journal} {\bibinfo
  {journal} {Nature Nanotechnology}\ }\textbf {\bibinfo {volume} {5}},\
  \bibinfo {pages} {722--726} (\bibinfo {year} {2010})}\BibitemShut {NoStop}%
\bibitem [{\citenamefont {Toledo}\ and\ \citenamefont
  {Krambrock}(2020)}]{Toledo_2020}%
  \BibitemOpen
  \bibfield  {author} {\bibinfo {author} {\bibfnamefont {J.~R.}\ \bibnamefont
  {Toledo}}\ and\ \bibinfo {author} {\bibfnamefont {K.}~\bibnamefont
  {Krambrock}},\ }\bibfield  {title} {\enquote {\bibinfo {title}
  {Identification and thermal stability of point defects in neutron-irradiated
  hexagonal boron nitride (h-{BN})},}\ }\href {\doibase
  10.1088/1361-6463/abc37c} {\bibfield  {journal} {\bibinfo  {journal} {Journal
  of Physics D: Applied Physics}\ }\textbf {\bibinfo {volume} {54}},\ \bibinfo
  {pages} {065303} (\bibinfo {year} {2020})}\BibitemShut {NoStop}%
\bibitem [{\citenamefont {Toledo}\ \emph {et~al.}(2018)\citenamefont {Toledo},
  \citenamefont {de~Jesus}, \citenamefont {Kianinia}, \citenamefont {Leal},
  \citenamefont {Fantini}, \citenamefont {Cury}, \citenamefont {S\'afar},
  \citenamefont {Aharonovich},\ and\ \citenamefont
  {Krambrock}}]{PhysRevB.98.155203}%
  \BibitemOpen
  \bibfield  {author} {\bibinfo {author} {\bibfnamefont {J.~R.}\ \bibnamefont
  {Toledo}}, \bibinfo {author} {\bibfnamefont {D.~B.}\ \bibnamefont
  {de~Jesus}}, \bibinfo {author} {\bibfnamefont {M.}~\bibnamefont {Kianinia}},
  \bibinfo {author} {\bibfnamefont {A.~S.}\ \bibnamefont {Leal}}, \bibinfo
  {author} {\bibfnamefont {C.}~\bibnamefont {Fantini}}, \bibinfo {author}
  {\bibfnamefont {L.~A.}\ \bibnamefont {Cury}}, \bibinfo {author}
  {\bibfnamefont {G.~A.~M.}\ \bibnamefont {S\'afar}}, \bibinfo {author}
  {\bibfnamefont {I.}~\bibnamefont {Aharonovich}}, \ and\ \bibinfo {author}
  {\bibfnamefont {K.}~\bibnamefont {Krambrock}},\ }\bibfield  {title} {\enquote
  {\bibinfo {title} {Electron paramagnetic resonance signature of point defects
  in neutron-irradiated hexagonal boron nitride},}\ }\href {\doibase
  10.1103/PhysRevB.98.155203} {\bibfield  {journal} {\bibinfo  {journal} {Phys.
  Rev. B}\ }\textbf {\bibinfo {volume} {98}},\ \bibinfo {pages} {155203}
  (\bibinfo {year} {2018})}\BibitemShut {NoStop}%
\bibitem [{\citenamefont {Yang}\ and\ \citenamefont
  {Liu}(2008)}]{PhysRevB.78.085315}%
  \BibitemOpen
  \bibfield  {author} {\bibinfo {author} {\bibfnamefont {Wen}\ \bibnamefont
  {Yang}}\ and\ \bibinfo {author} {\bibfnamefont {Ren-Bao}\ \bibnamefont
  {Liu}},\ }\bibfield  {title} {\enquote {\bibinfo {title} {Quantum many-body
  theory of qubit decoherence in a finite-size spin bath},}\ }\href
  {https://link.aps.org/doi/10.1103/PhysRevB.78.085315} {\bibfield  {journal}
  {\bibinfo  {journal} {Phys. Rev. B}\ }\textbf {\bibinfo {volume} {78}},\
  \bibinfo {pages} {085315} (\bibinfo {year} {2008})}\BibitemShut {NoStop}%
\bibitem [{\citenamefont {Onizhuk}\ \emph {et~al.}(2021)\citenamefont
  {Onizhuk}, \citenamefont {Miao}, \citenamefont {Blanton}, \citenamefont {Ma},
  \citenamefont {Anderson}, \citenamefont {Bourassa}, \citenamefont
  {Awschalom},\ and\ \citenamefont {Galli}}]{PRXQuantum.2.010311}%
  \BibitemOpen
  \bibfield  {author} {\bibinfo {author} {\bibfnamefont {Mykyta}\ \bibnamefont
  {Onizhuk}}, \bibinfo {author} {\bibfnamefont {Kevin~C.}\ \bibnamefont
  {Miao}}, \bibinfo {author} {\bibfnamefont {Joseph~P.}\ \bibnamefont
  {Blanton}}, \bibinfo {author} {\bibfnamefont {He}~\bibnamefont {Ma}},
  \bibinfo {author} {\bibfnamefont {Christopher~P.}\ \bibnamefont {Anderson}},
  \bibinfo {author} {\bibfnamefont {Alexandre}\ \bibnamefont {Bourassa}},
  \bibinfo {author} {\bibfnamefont {David~D.}\ \bibnamefont {Awschalom}}, \
  and\ \bibinfo {author} {\bibfnamefont {Giulia}\ \bibnamefont {Galli}},\
  }\bibfield  {title} {\enquote {\bibinfo {title} {Probing the coherence of
  solid-state qubits at avoided crossings},}\ }\href {\doibase
  10.1103/PRXQuantum.2.010311} {\bibfield  {journal} {\bibinfo  {journal} {PRX
  Quantum}\ }\textbf {\bibinfo {volume} {2}},\ \bibinfo {pages} {010311}
  (\bibinfo {year} {2021})}\BibitemShut {NoStop}%
\bibitem [{\citenamefont {Florez}\ and\ \citenamefont
  {Morell}(2026)}]{Florez2026}%
  \BibitemOpen
  \bibfield  {author} {\bibinfo {author} {\bibfnamefont {Juan~M.}\ \bibnamefont
  {Florez}}\ and\ \bibinfo {author} {\bibfnamefont {Eric~Suárez}\ \bibnamefont
  {Morell}},\ }\bibfield  {title} {\enquote {\bibinfo {title} {Tuning
  boron-vacancy qubit coherence through layer number in hBN},}\ }\href
  {https://arxiv.org/abs/2609.01812} {\bibfield  {journal} {\bibinfo  {journal}
  {arXiv:2609.01812}\ } (\bibinfo {year} {2026})}\BibitemShut {NoStop}%
\bibitem [{\citenamefont {Liu}\ \emph {et~al.}(2025)\citenamefont {Liu},
  \citenamefont {Li}, \citenamefont {Guo}, \citenamefont {Zeng}, \citenamefont
  {Xie}, \citenamefont {Liu}, \citenamefont {Ma}, \citenamefont {Wu},
  \citenamefont {Wang}, \citenamefont {Wang}, \citenamefont {Ren},
  \citenamefont {Ao}, \citenamefont {Xu}, \citenamefont {Tang}, \citenamefont
  {Gali}, \citenamefont {Li},\ and\ \citenamefont {Guo}}]{Liu2025}%
  \BibitemOpen
  \bibfield  {author} {\bibinfo {author} {\bibfnamefont {Wei}\ \bibnamefont
  {Liu}}, \bibinfo {author} {\bibfnamefont {Song}\ \bibnamefont {Li}}, \bibinfo
  {author} {\bibfnamefont {Nai-Jie}\ \bibnamefont {Guo}}, \bibinfo {author}
  {\bibfnamefont {Xiao-Dong}\ \bibnamefont {Zeng}}, \bibinfo {author}
  {\bibfnamefont {Lin-Ke}\ \bibnamefont {Xie}}, \bibinfo {author}
  {\bibfnamefont {Jun-You}\ \bibnamefont {Liu}}, \bibinfo {author}
  {\bibfnamefont {Yu-Hang}\ \bibnamefont {Ma}}, \bibinfo {author}
  {\bibfnamefont {Ya-Qi}\ \bibnamefont {Wu}}, \bibinfo {author} {\bibfnamefont
  {Yi-Tao}\ \bibnamefont {Wang}}, \bibinfo {author} {\bibfnamefont {Zhao-An}\
  \bibnamefont {Wang}}, \bibinfo {author} {\bibfnamefont {Jia-Ming}\
  \bibnamefont {Ren}}, \bibinfo {author} {\bibfnamefont {Chun}\ \bibnamefont
  {Ao}}, \bibinfo {author} {\bibfnamefont {Jin-Shi}\ \bibnamefont {Xu}},
  \bibinfo {author} {\bibfnamefont {Jian-Shun}\ \bibnamefont {Tang}}, \bibinfo
  {author} {\bibfnamefont {Adam}\ \bibnamefont {Gali}}, \bibinfo {author}
  {\bibfnamefont {Chuan-Feng}\ \bibnamefont {Li}}, \ and\ \bibinfo {author}
  {\bibfnamefont {Guang-Can}\ \bibnamefont {Guo}},\ }\bibfield  {title}
  {\enquote {\bibinfo {title} {Experimental observation of spin defects in the
  van der Waals material GeS$_2$},}\ }\href
  {https://doi.org/10.1021/acs.nanolett.5c03575} {\bibfield  {journal}
  {\bibinfo  {journal} {Nano Letters}\ }\textbf {\bibinfo {volume} {25}},\
  \bibinfo {pages} {16330--16339} (\bibinfo {year} {2025})}\BibitemShut
  {NoStop}%
\bibitem [{\citenamefont {Vaidya}\ \emph {et~al.}(2025)\citenamefont {Vaidya},
  \citenamefont {Gao}, \citenamefont {Dikshit}, \citenamefont {Fang},
  \citenamefont {Llacsahuanga~Allcca}, \citenamefont {Chen}, \citenamefont
  {Yan},\ and\ \citenamefont {Li}}]{Vaidya2025}%
  \BibitemOpen
  \bibfield  {author} {\bibinfo {author} {\bibfnamefont {Sumukh}\ \bibnamefont
  {Vaidya}}, \bibinfo {author} {\bibfnamefont {Xingyu}\ \bibnamefont {Gao}},
  \bibinfo {author} {\bibfnamefont {Saakshi}\ \bibnamefont {Dikshit}}, \bibinfo
  {author} {\bibfnamefont {Zhenyao}\ \bibnamefont {Fang}}, \bibinfo {author}
  {\bibfnamefont {Andres~E.}\ \bibnamefont {Llacsahuanga~Allcca}}, \bibinfo
  {author} {\bibfnamefont {Yong~P.}\ \bibnamefont {Chen}}, \bibinfo {author}
  {\bibfnamefont {Qimin}\ \bibnamefont {Yan}}, \ and\ \bibinfo {author}
  {\bibfnamefont {Tongcang}\ \bibnamefont {Li}},\ }\bibfield  {title} {\enquote
  {\bibinfo {title} {Coherent spins in van der Waals semiconductor GeS$_2$ at
  ambient conditions},}\ }\href {https://doi.org/10.1021/acs.nanolett.5c03567}
  {\bibfield  {journal} {\bibinfo  {journal} {Nano Letters}\ }\textbf {\bibinfo
  {volume} {25}},\ \bibinfo {pages} {14356--14362} (\bibinfo {year}
  {2025})}\BibitemShut {NoStop}%
\end{thebibliography}
\end{document}